\documentclass{article}
\ifdefined\pdfinfoomitdate\pdfinfoomitdate=1\fi
\ifdefined\pdfsuppressptexinfo\pdfsuppressptexinfo=15\fi
\ifdefined\pdftrailerid\pdftrailerid{}\fi
\usepackage{iclr2027_conference,times}
\usepackage[T1]{fontenc}
\usepackage{amsmath,amssymb,amsthm,mathtools}
\usepackage{graphicx,booktabs,array,longtable,multirow}
\usepackage{wrapfig}
\usepackage{algorithm,algpseudocode}
\usepackage{enumitem,needspace,placeins}
\usepackage{xcolor}
\usepackage{hyperref}
\definecolor{FWLinkRose}{HTML}{8B526B}
\definecolor{FWCiteLilac}{HTML}{716096}
\definecolor{FWUrlTeal}{HTML}{2F777B}
\usepackage{xurl}
\hypersetup{colorlinks=true,linkcolor=FWLinkRose,citecolor=FWCiteLilac,urlcolor=FWUrlTeal}
\usepackage[capitalise,nameinlink]{cleveref}
\crefname{figure}{Figure}{Figures}\crefname{equation}{Equation}{Equations}
\newtheorem{theorem}{Theorem}
\newtheorem{lemma}[theorem]{Lemma}
\newtheorem{proposition}[theorem]{Proposition}

\theoremstyle{remark}
\usepackage{caption}
\setlist[itemize,enumerate]{leftmargin=*,labelindent=0pt,labelsep=0.5em,
  itemsep=1pt,topsep=2pt,parsep=0pt,partopsep=0pt}
\usepackage{fontawesome5}
\newcommand{\repo}{sarinstein-yan/exact-probability-powering}
\newcommand{\linktt}{\fontencoding{T1}\fontfamily{ntxtt}\selectfont} %
\newcommand{\repolink}{\href{https://github.com/\repo}{\linktt github.com/\repo}}
\newcommand{\codelink}{{\centering\small\vspace{-1.6ex}\faGithub\hspace{0.4em}\textbf{Code}\hspace{0.6em}\repolink\par}}

\title{Exact Probability Powering from Samples\\Alone at the Collision Scale}
\author{%
  Xianquan Yan$^{1,2*\dagger}$\hspace{0.65em}%
  Kehan Liu$^{1*}$\hspace{0.65em}%
  Zhaoyun Chen$^{1}$\hspace{0.65em}%
  Kenji Kawaguchi$^{2\dagger}$\hspace{0.65em}%
  Ching Hua Lee$^{1\dagger}$
  \\
  \small
  Department of \{$^{1}$Physics, $^{2}$Computer Science\}, National University of Singapore
}
\hypersetup{pdftitle={Exact Probability Powering from Samples Alone at the Collision Scale},pdfauthor={Xianquan Yan; Kehan Liu; Zhaoyun Chen; Kenji Kawaguchi; Ching Hua Lee}}
\AddToHook{env/lemma/begin}{\crefalias{theorem}{lemma}}
\AddToHook{env/proposition/begin}{\crefalias{theorem}{proposition}}
\iclrfinalcopy

\begin{document}
\maketitle
\lhead{Published as a conference paper at ICLR 2027}
\begingroup\makeatletter\let\@footnotetext\H@@footnotetext\makeatother
\renewcommand{\thefootnote}{}\footnotetext{\hspace*{-1.8em}\fontsize{8.4}{10}\selectfont$^*$Equal contribution.\enspace $^\dagger$Corresponding authors: \href{mailto:yanx@u.nus.edu}{\linktt yanx@u.nus.edu}, \href{mailto:kenji@comp.nus.edu.sg}{\linktt kenji@comp.nus.edu.sg}, \href{mailto:phylch@nus.edu.sg}{\linktt phylch@nus.edu.sg}.}
\endgroup
\addtocontents{toc}{\protect\setcounter{tocdepth}{-1}}

\begin{abstract}
Temperature sampling normally needs the probability distribution, yet many systems, from simulators to language models reasoning toward a final answer, provide only \textit{samples}. We ask how to sample exactly at temperature $1/k$ from samples alone, drawing each outcome with probability proportional to $p_i^k$, the $k$th power of its probability, for a fixed integer $k\geq2$ (probability powering). Known approaches face a trade-off between speed and exactness. Classical rejection sampling, which keeps an outcome only when $k$ fresh samples agree, is exact but slow: with $n$ equally likely outcomes, it needs $\Theta(n^{k-1})$ samples. The first-collision shortcut, which returns the first outcome to appear $k$ times among all samples drawn so far (a $k$-fold collision), is fast---needing only $\Theta(n^{1-1/k})$ samples---but biased. Refined collision-based methods reduce this bias but remain approximate. In this work, we show that this trade-off is unnecessary. We define the \textit{collision map}, a random update built from one collision and the other outcomes seen before it, and prove that it preserves the target distribution. Our sampler, \textbf{Collision-map CFTP}, composes these maps backward in time (coupling from the past) \textit{without knowing} the probabilities or which outcomes are possible. It returns an \textit{exact} output after a bounded expected number of collisions, needing only $\Theta(n^{1-1/k})$ samples instead of rejection's $\Theta(n^{k-1})$. Conversely, every sampler that is exact for every distribution must see its output $k$ times before returning it, so none can beat this method on \textit{any} input by more than a factor depending only on $k$ (instance optimality). \textit{Exactness thus costs only a constant factor over the biased shortcut}, e.g., for squaring, we prove that this factor is below $11$ on every input and tends to $8/3$ on large uniform inputs. Simulations match the predicted costs and output distributions. At temperature $1/2$ over a million equally likely outcomes, our Collision-map CFTP uses about 3,400 samples per output on average, whereas rejection needs about 2,100,000. On final answers of language models at temperature $1/4$, it needs 16 to 384 times fewer generations than rejection. All theorems are formally verified in Lean~4.
\end{abstract}
\codelink

\section{Introduction}\label{sec:intro}
Lowering the temperature of a distribution to $1/k$ reweights each outcome of probability $p_i$ in proportion to $p_i^k$. The usual logit rescaling requires access to probabilities \citep{holtzman2020degeneration}, but many generators and simulators provide only samples. Even with token probabilities, the probability of a final answer is an intractable sum over the reasoning paths that reach it \citep{dohan2022cascades,kuhn2023semantic}. A fixed rule extracting the answer from each generation nevertheless gives samples of that answer \citep{wang2023selfconsistency,chen2023universal}. \textit{Using samples alone, how can we draw exactly from the temperature-$1/k$ distribution, and what does it cost?}

We study this question for a fixed integer $k\geq2$ and an unknown discrete distribution $p$. We call the outcome of a sample its \emph{label}, for example the extracted final answer, and the sampler can only test whether two labels are equal. The target of \emph{probability powering} is the \emph{powered distribution}, the conditional law of the common label of $k$ independent samples $X_1,\ldots,X_k$ given that they agree:
\[
 \mathbb P(X_1=i\mid X_1=\cdots=X_k)
 =\frac{p_i^k}{\sum_jp_j^k}=:q_k(i).
\]
It remains random but favors labels on which independent samples are likely to agree: an odds ratio of two becomes $2^k$. Token-by-token temperature changes do not give even the powered distribution of full sequences \citep[Proposition~1]{karan2026reasoning}, and neither they nor majority voting over a finite batch generally gives $q_k$. An exact sample needs no tuning parameter whose adequate value depends on the unknown $p$, keeps downstream Monte Carlo averages unbiased, and provides a ground truth for approximate sharpening.

The agreement formula suggests the classical exact method: draw $k$ samples, return their common label if they all agree, and otherwise start again. This is the basic rejection approach to Bernoulli factories \citep{morina2022}, and the continuous autoregressive language model CALM uses it for exact temperature sampling \citep{calm2025}. Its expected cost is of order $1/\sum_jp_j^k$, that is, $n^{k-1}$ on $n$ equally likely labels, even for \emph{early-abort rejection}, which abandons each group at its first mismatch. Matches anywhere in the stream arrive far sooner. By the generalized birthday problem \citep{flajolet1992,holst1995,camarri2000}, some label appears $k$ times (a \emph{$k$-fold collision}) after order $n^{1-1/k}$ samples (\cref{thm:power-factory}). However, the first label to do so, the \emph{winner}, generally does not have law $q_k$ (\cref{sec:first-winner}). Methods that exploit collisions have been approximate. For lattice algorithms, \citet{adrs2015} construct an approximate sampler for the squared distribution $q_2$. For temperature sampling, CALM also gives a more sample-efficient batch method that weights each label by its number of matching $k$-subsets in a large batch. The method is consistent but biased for every finite batch \citep{calm2025}. Must exactness give up the speed of collisions?

\paragraph{Exactness at the collision scale.}
We show that it need not, and that no \emph{universal exact} sampler, one exact for every input distribution, can beat the collision speed. Let $J_k$ count samples through the first time any label has appeared $k$ times, and write $\|p\|_k=(\sum_ip_i^k)^{1/k}$. Our sampler returns an exact sample from $q_k$ using at most $C_k\,\mathbb E_pJ_k$ samples on average, where $C_k$ depends only on $k$. Conversely, every universal exact sampler must have seen its returned label $k$ times, so it uses at least $\mathbb E_pJ_k$ samples. Since $\mathbb E_pJ_k$ is within factors depending only on $k$ of $1/\|p\|_k$, these bounds determine the optimal expected cost on every input up to such a factor (\emph{instance optimality}). In terms of the R\'enyi entropy $H_k(p)=\frac{1}{1-k}\log\sum_ip_i^k$ \citep{renyi1961}, exact powering costs order $e^{(1-1/k)H_k(p)}$ samples, whereas rejection costs order $e^{(k-1)H_k(p)}$. On $n$ equally likely labels, $H_k(p)=\log n$. The sampler needs no probabilities and no knowledge of the support, which may be countably infinite.

\paragraph{Matching bounds.}
Both bounds are governed by $k$-fold repetition. A universal exact sampler cannot return a label seen fewer than $k$ times: doing so would give it too much output probability when it is rare (\cref{sec:lower-bound}). For the upper bound, we retain both the winner and the other labels seen in each \emph{collision block}, the samples through a first $k$-fold collision. They define a random \emph{collision map} preserving $q_k$. Coupling from the past \citep[CFTP,][]{propp1996} composes independent maps until all starting labels give the same output (\emph{coalescence}), which is then exact. The expected cost is $\mathbb E_pJ_k$ times the expected number of blocks. To bound the latter independently of $p$, we analyze the maps composed in the order drawn: after $k$ blocks, every possible output other than at most $k-1$ winners must have appeared in all the blocks. The same power sum that controls block lengths bounds the expected number of these shared labels; each later block merges any two remaining outputs with probability bounded below in terms of $k$ (\cref{sec:main-coalescence}).

\paragraph{Contributions.}
\begin{itemize}
\item \textbf{Exact powering at the collision scale.} Collision-map CFTP (\cref{sec:collision-algorithm}) needs only IID samples and label comparisons, returns an exact sample from $q_k$ on any countable support, and uses at most $C_k\mathbb E_pJ_k\leq kC_k/\|p\|_k$ samples in expectation, with $C_2<11$ (\cref{thm:power-factory}). On $n$ equally likely labels this is of order $n^{1-1/k}$, whereas rejection needs order $n^{k-1}$.
\item \textbf{A matching lower bound on every input.} Any universal exact sampler draws at least $J_k$ samples almost surely (\cref{thm:universal-lower-bound}). The biased first-collision shortcut pays exactly this lower bound, and exactness adds a factor depending only on $k$.
\item \textbf{Exact sampling without a known state space.} A collision map gives a transition that is reversible for $q_k$. The composed map is stored as a default output plus a finite dictionary of exceptions, so an empty dictionary certifies coalescence. Intersecting $k$ independent blocks bounds the expected number of possible outputs independently of the support (\cref{sec:construction,sec:analysis}). These tools may transfer to other CFTP constructions on unknown countable spaces.
\item \textbf{Exact constants, experiments, and verification.} On large uniform inputs the mean number of blocks tends to an explicit constant between $k$ and $k+1$ ($8/3$ for squaring), and simulations match the predicted cost and output law (\cref{sec:main-uniform}). On final answers of language models, exactness costs a small factor over the lower bound and far fewer generations than rejection (\cref{sec:llm}). All theorems, lemmas, and propositions are formally verified (\cref{sec:lean-verification}) in Lean~4 with Mathlib \citep{moura2021lean,mathlib2020}.
\end{itemize}

\paragraph{Relation to prior work.}
Bernoulli factories turn flips of a coin with unknown bias into flips with a transformed bias \citep{keane1994,nacuperes2005,latuszynski2011,huber2016,huber2017}, with multivariate extensions for exact reductions and combinatorial sampling \citep{dughmi2017,niazadeh2023}. The closest framework, Dice Enterprise \citep{morina2022}, constructs a reversible Markov chain for rational transformations, including integer powers, on a known finite alphabet and samples its stationary law by CFTP. Its state space and its general cost bound grow with the alphabet (\cref{sec:sampling-connections}). We drive the chain with collision blocks instead, allowing unknown countable support, and establish matching sample-cost bounds on every input. Marginal sharpening targets the same answer distribution using token probabilities conditioned on sampled reasoning traces \citep{marginal2026}; full-sequence power samplers also use likelihoods \citep{karan2026reasoning,azizi2026powersmc,ji2026scalable,zhou2026cutting}. Our sampler requires only IID outputs. \cref{sec:sampling-connections} compares other exact-sampling frameworks and the related collision scale in entropy estimation.

\section{Problem formulation and main results}
\label{sec:theory}
To compare algorithms with the same information, we first specify their access to the unknown distribution. We consider a fixed countable label universe $\mathcal{X}$ with at least two possible labels. A sampling oracle returns independent and identically distributed (IID) samples from one fixed, unknown distribution $p$ on $\mathcal{X}$, whose positive support (the labels with $p_i>0$) may be finite or countably infinite. This models a generator whose outputs can be compared but whose probabilities cannot be queried. For a fixed integer $k\geq 2$, define
\[
 S_k=\sum_{i\in\mathcal{X}}p_i^k,\qquad
 \|p\|_k=S_k^{1/k},\qquad q_k(i)=\frac{p_i^k}{S_k}.
\]
The sampler receives $k$ and can compare labels. It receives no probabilities, support enumeration, support-size bound, or other $p$-dependent information. A \emph{universal exact sampler} is one algorithm that terminates almost surely and returns an exact sample from $q_k$ for every distribution in this model, which is what not knowing $p$ means. We measure the cost of one output by the total number of samples drawn, including discarded ones, since each sample is one call to the generator. The \emph{first $k$-fold collision time} $J_k$ counts samples through the first occurrence of any label for the $k$th time, including the final one. Write $\mu_k=\mathbb{E}_p[J_k]$. In $O_k$ and $\Theta_k$, the hidden constants depend on $k$ alone, not on the size of the support.

\subsection{Complexity guarantees}
\label{sec:guarantees}\label{sec:main-guarantees}
\cref{sec:collision-algorithm}, constructed in \cref{sec:construction}, repeatedly draws collision blocks and uses each block to define a random map from labels to labels.
\begin{theorem}[Exact sampling with cost at the collision scale]
\label{thm:power-factory}
There is a finite constant $C_k$ depending only on $k$ such that, for every distribution in the stated oracle model, \cref{sec:collision-algorithm} terminates almost surely and returns an exact sample from $q_k$, and its total number of samples $N$ satisfies
\[
 \mathbb{E}_p[N]
 \leq C_k\mu_k\leq\frac{kC_k}{\|p\|_k},\qquad
 \mu_k\geq\frac{(k!)^{1/k}\Gamma(1+1/k)}{\|p\|_k}.
\]
For $k=2$, one may take $C_2=691/64<11$, hence $\mathbb{E}_p[N]<11\mu_2\leq22/\|p\|_2$. The expected number of dictionary operations and the expected peak number of stored label entries are $O_k(1/\|p\|_k)$.
\end{theorem}

\begin{theorem}[An instancewise lower bound for universal exact samplers]
\label{thm:universal-lower-bound}
Let $\mathcal B$ be a universal exact sampler. For every fixed $p$, its returned label has already occurred at least $k$ times almost surely. Consequently, its sample count $N_{\mathcal{B}}$ satisfies $N_{\mathcal{B}}\geq J_k$ almost surely and $\mathbb{E}_p[N_{\mathcal{B}}]\geq\mu_k$. \cref{sec:collision-algorithm} is therefore within a factor $C_k$ of every such algorithm's expected cost on each individual $p$.
\end{theorem}
\paragraph{Necessity and sufficiency on each input.}
For our sample count $N$, the two theorems give
\[
 \mu_k
 \leq\inf_{\mathcal B\ \mathrm{universal\ exact}}\mathbb E_p[N_{\mathcal B}]
 \leq\mathbb E_p[N]
 \leq C_k\mu_k.
\]
The sampler is therefore optimal on every input, not only on the hardest one, up to a factor depending only on $k$. Support size alone does not describe this complexity, since distributions on the same support can have very different $\|p\|_k$. The sampler adapts through the lengths of its collision blocks without estimating this norm. The gain over rejection holds input by input: rejection costs between $2/S_k$ and $k/S_k=k/\|p\|_k^k$ samples, so our cost is within a factor depending only on $k$ of the $k$th root of the rejection cost.\footnote{On small supports this factor can outweigh the gain. On a fair coin, for example, our sampler costs $5$, $33/2$, and $93/2$ samples for $k=2,3,4$, whereas early-abort rejection costs $4$, $10$, and $22$ (\cref{sec:binary-boundary}).}

For this construction the factor $\mathbb E_p[N]/\mu_k$ tends to a value between $k$ and $k+1$ on large uniform inputs (\cref{sec:main-uniform}) but equals $2^{k-1}$ on a fair coin (\cref{sec:binary-boundary}), so very low temperatures remain costly. The comparison class is essential: a sampler promised a uniform input could return its first sample, because powering leaves a uniform distribution unchanged.

\section{Every universal exact sampler must wait for a collision}
\label{sec:lower-bound}
The lower bound does not depend on our construction, so we prove it first. It sets the benchmark that the construction must meet. Consider an arbitrary algorithm with internal randomness independent of $p$. For an observed history $w$ (a finite sequence of labels) and a proposed output $i$, let $c_w(i)$ be the probability, over that internal randomness, that the algorithm stops after precisely this history and returns $i$. Because the sampler does not know $p$, this probability is the same for every input distribution. The contribution of this history to the probability of returning $i$ is
\[
 c_w(i)\prod_{t=1}^{|w|}p_{w_t},\qquad c_w(i)\geq0.
\]
Suppose a possible stopped history contained only $r<k$ copies of its returned label $i$. Give $i$ probability $\varepsilon$ and assign the remaining mass $1-\varepsilon$ according to a fixed distribution $h$ that gives positive mass to the other labels in the history. This history alone contributes
\[
 c\varepsilon^r(1-\varepsilon)^{|w|-r},\qquad c=c_w(i)\prod_{t:\,w_t\ne i}h_{w_t}>0,
\]
whereas exactness requires total output probability
\[
 q_k(i)=\frac{\varepsilon^k}{\varepsilon^k+(1-\varepsilon)^k\sum_jh_j^k}
 =O(\varepsilon^k).
\]
As $\varepsilon\downarrow0$, these are incompatible, and other histories cannot cancel a positive contribution. Countability lets us extract such a history whenever, for some $p$, the returned label has fewer than $k$ copies with positive probability. Hence at least $k$ copies of the returned label must have been observed. Consequently, $N_{\mathcal B}\geq J_k$ almost surely on each input (\cref{sec:proof-universal-lower-bound}).

The argument uses universality, since the same algorithm must remain exact as one label's mass varies. It still applies when a finite set of at least two possible labels is known in advance, provided the sampler is exact for every probability vector on it. Because $N_{\mathcal B}\geq J_k$ holds almost surely on the same sample stream, the bound also applies to every quantile of the cost, not only its mean. \textbf{A collision is therefore necessary, but its winner need not have law $q_k$.}

\section{Turning collisions into exact samples}
\label{sec:construction}
\begin{figure}[t]
\centering
\includegraphics[width=\linewidth]{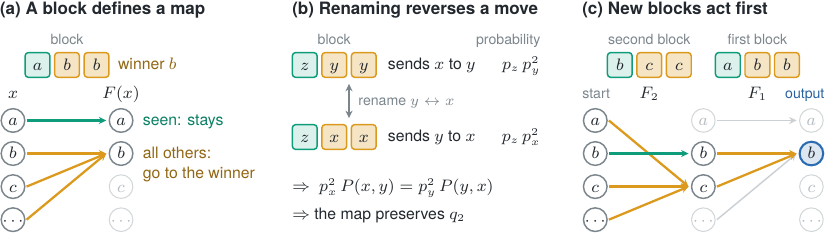}
\caption{\textbf{The construction at $k=2$.} (a) Label $b$ is the first to appear twice and wins the block. The collision map keeps the other seen label $a$ in place and sends every remaining label to $b$. (b) Renaming $y$ as $x$ turns a block that sends $x$ to $y$ into one that sends $y$ to $x$, and only changes $p_y^2$ to $p_x^2$ in its probability. $P(x,y)$ sums over all blocks that send $x$ to $y$. (c) Each new block acts before the earlier ones. After two blocks every starting label reaches $b$, so the sampler returns $b$. Pale labels are not reached.}
\label{fig:construction}
\end{figure}

A first collision supplies both a winner and a finite set of other observed labels. The construction retains this set rather than discarding the information it contains. We treat labels as the states of a Markov chain with stationary law $q_k$. Each collision block supplies one random step (\cref{sec:collision-map}), and coupling from the past composes steps until the starting state no longer matters (\cref{sec:cftp}). \cref{fig:construction} shows both for squaring.

\subsection{The first collision is biased}
\label{sec:first-winner}
The winner's law already differs from $q_k$ on two labels. Let labels $a$ and $b$ have probabilities $u$ and $1-u$, and consider squaring. Label $a$ is the first to repeat in exactly three ways: $(a,a)$, $(a,b,a)$, or $(b,a,a)$. Its probability of winning is therefore
\[
 u^2+2u^2(1-u)=u^2(3-2u),
\]
whereas $q_2$ gives it probability $u^2/(u^2+(1-u)^2)$. These functions agree at $u=1/2$ but differ in general. A correct construction must account for the labels encountered before the winner, even though those labels are not returned immediately.

\subsection{A collision map preserves the powered distribution}
\label{sec:collision-map}\label{sec:main-collision-invariance}
Call the samples through $J_k$, including the final one, a \emph{collision block}. Draw one such block. Its winner $y$ is the label whose count first reaches $k$. Let $\mathcal S$ be all labels seen in the block, and let $A=\mathcal S\setminus\{y\}$ be its nonwinning labels. Define the \emph{collision map}
\[
 F(x)=\begin{cases}x,&x\in A,\\y,&x\notin A.\end{cases}
\]
The map leaves each nonwinning seen label in place, whether seen once or up to $k-1$ times, and sends the winner and every unseen label to the winner. Its image is the finite set $\mathcal S$. For example, at $k=2$ the block $(a,b,b)$ fixes $a$ and sends every other label to $b$ (\cref{fig:construction}a).

\textbf{Although the winner alone is biased, the map preserves $q_k$}: if $x\sim q_k$ independently of the block, then $F(x)\sim q_k$. For fixed labels $x,y$, write $P(x,y)=\mathbb P(F(x)=y)$ for the transition kernel of a single random map. For distinct positive-mass $x,y$, the transition $x\to y$ occurs precisely when $y$ wins the collision block and $x$ is absent. For example, at $k=2$ and for distinct $x,y,z$, the history $(z,y,y)$ contributes $p_zp_y^2$ to $P(x,y)$. Renaming $y$ as $x$ gives $(z,x,x)$, contributing $p_zp_x^2$ to $P(y,x)$ (\cref{fig:construction}b). For general $k$, because $x$ is absent from every history realizing $x\to y$, renaming $y$ as $x$ pairs these histories one-to-one with those realizing $y\to x$ and replaces the $k$ winner factors $p_y^k$ by $p_x^k$. Summing over histories gives
\begin{equation}
 P(x,y)=p_y^kR_k(x,y),\qquad R_k(x,y)=R_k(y,x).
 \label{eq:main-reversible}
\end{equation}
Here $R_k(x,y)$ is the common sum of the remaining factors. Consequently,
\[
 q_k(x)P(x,y)=\frac{p_x^kp_y^k}{S_k}R_k(x,y)=q_k(y)P(y,x).
\]
Thus the kernel is reversible with stationary distribution $q_k$ (\cref{lem:map-reversibility}). The proof in \cref{sec:proof-map-stationarity} writes $R_k$ as a nonnegative countable sum and needs no finite support. The sampler never computes these probabilities.

\needspace{6\baselineskip}
\subsection{Coupling from the past with a finite representation}
\label{sec:cftp}

A single random map sends an independent $q_k$-distributed input to another sample from $q_k$, but drawing that input is our goal. CFTP removes the need for it by applying the same random maps to every possible starting label \citep{propp1996,propp1998}. Maps from independent collision blocks are drawn one at a time as $F_1,F_2,\ldots$, and each newly drawn map is applied first, as if it acted further in the past. After $m$ maps the composition is $G_m=F_1\circ\cdots\circ F_m$, and \emph{coalescence} means that $G_m$ is a constant function.

For example, reuse the block $(a,b,b)$ above for $F_1$, and let $F_2$ come from $(b,c,c)$, with $a,b,c$ distinct. The new map $F_2$ fixes $b$ and sends every other label to $c$. Since $F_1$ sends both $b$ and $c$ to $b$, applying $F_2$ first gives $G_2=F_1\circ F_2\equiv b$ (\cref{fig:construction}c).

\captionsetup[wrapfigure]{hypcap=false}
\begin{wrapfigure}{r}{0.45\textwidth}
\begin{minipage}{\linewidth}
\setlength{\intextsep}{0pt}
\begin{algorithm}[H]
\caption{Collision-map CFTP}
\label{sec:collision-algorithm}
\begin{algorithmic}[1]
\Require IID oracle $\operatorname{draw}()$, integer $k\geq2$
\Function{CollisionMap}{$k$}
  \State $M\gets\varnothing$\Comment{label counts}
  \Repeat
    \State $y\gets\operatorname{draw}()$
    \State $M[y]\gets\operatorname{lookup}(M,y,0)+1$
  \Until{$M[y]=k$}
  \State \Return $(y,\operatorname{keys}(M)\setminus\{y\})$
\EndFunction
\State $(y,A)\gets\Call{CollisionMap}{k}$
\State $d\gets y$; $D\gets\{x\mapsto x:x\in A\}$
\While{$D\ne\varnothing$}
  \State $(y,A)\gets\Call{CollisionMap}{k}$
  \State $d'\gets\operatorname{lookup}(D,y,d)$
  \State $D'\gets\varnothing$
  \ForAll{$x\in A$}
    \State $v\gets\operatorname{lookup}(D,x,d)$
    \If{$v\ne d'$}
      \State $D'[x]\gets v$
    \EndIf
  \EndFor
  \State $(d,D)\gets(d',D')$
\EndWhile
\State \Return $d$
\end{algorithmic}
\end{algorithm}
\end{minipage}
\end{wrapfigure}

For each fixed $m$, the random composition $G_m$ preserves $q_k$ in distribution. Once $G_m$ is constant, every later $G_{m'}=G_m\circ F_{m+1}\circ\cdots\circ F_{m'}$ keeps that value, which makes the stopped output exact (\cref{sec:main-exactness-lower}). A forward composition $F_m\circ\cdots\circ F_1$ can change its constant value when the next map is applied last, so stopping it the first time it becomes constant can bias the output.

On an infinite universe the maps cannot be applied label by label, but they need not be: $G_m$ is determined by a default output $d$ and a finite dictionary $D$ of exceptions to that default. For a new map $(y,A)$, the composition $G_m\circ F$ equals $G_m(x)$ on $A$ and $G_m(y)$ outside $A$. Its representation is therefore
\[
 \begin{aligned}
 d'&=G_m(y),\\
 D'&=\{x\mapsto G_m(x):\\
   &\quad x\in A,\ G_m(x)\ne d'\}
 \end{aligned}
\]
with all evaluations using the old dictionary. In the pseudocode, $\operatorname{lookup}(D,x,d)$ returns $D[x]$ if present and $d$ otherwise. The new default is the output at the sampled winner $y$, so an empty $D'$ certifies that the composition is constant on all of $\mathcal X$, not only on the positive support. Every exception key has been observed, and \textbf{coalescence is a finite dictionary test}. Because the default can change, the update must evaluate every new nonwinning label, not only the old exception keys. \cref{sec:proof-finite-representation} gives an example and proves the representation by induction.

\section{Exactness and sample complexity}
\label{sec:analysis}
We now prove that the backward composition stops, that its output is exact, and that its expected cost is at the collision scale (full proofs in \cref{sec:proofs}). Let $T$ be the number of collision blocks used. Whether a new block is drawn depends only on the earlier blocks, so each drawn block still has mean length $\mu_k$ and the expected cost is $\mathbb EN=\mu_k\mathbb ET$ (\cref{sec:main-exactness-lower}). It therefore suffices to bound $\mu_k$ by a multiple of $1/\|p\|_k$ (\cref{sec:block-length}) and $\mathbb ET$ by a constant independent of $p$ (\cref{sec:main-coalescence}).

\subsection{The length of one collision block}
\label{sec:block-length}
Poissonization makes label counts independent at each fixed time: attach independent rate-one exponential gaps to the sample stream, giving label $i$ a Poisson process of rate $p_i$. If $\tau_k$ is the first time a label has arrived $k$ times and $\phi_k(t)=e^{-t}\sum_{r=0}^{k-1}t^r/r!$ is the probability that a Poisson variable of mean $t$ is below $k$, then $\mathbb P(\tau_k>t)=\prod_i\phi_k(p_it)$ \citep{holst1995}. A comparison of the logarithms of these survival functions gives
\begin{equation}
 e^{-(\|p\|_kt)^k/k!}\leq\mathbb P(\tau_k>t)\leq\phi_k(\|p\|_kt).
 \label{eq:main-collision-survival}
\end{equation}
The gaps have mean one, so $\mathbb E\tau_k=\mathbb EJ_k$, and integrating the two bounds yields the collision-time estimates in \cref{thm:power-factory} (\cref{lem:collision-cost}). The algorithm itself draws ordinary samples.

\subsection{Coalescence independent of the support size}
\label{sec:main-coalescence}
Invariance alone does not make the maps coalesce, and a bound that tracks every starting label would be useless on an infinite support. Instead we first reduce to a finite image, the set of possible outputs, whose expected size is uniformly bounded.

For analysis, it is convenient to apply maps in forward order, $F_m\circ\cdots\circ F_1$: each new map then acts directly on the current image. Because the maps are IID, this composition has the same law as $G_m$ for each fixed $m$. Write
\[
 I_m=\operatorname{im}(F_m\circ\cdots\circ F_1),\qquad K_m=|I_m|.
\]
Let $\mathcal S_j$ be the labels seen in block $j$, $y_j$ its winner, and $A_j=\mathcal S_j\setminus\{y_j\}$. A map sends every label outside its nonwinning set to its winner, so
\[
 F_j(I)\subseteq\{y_j\}\cup(I\cap A_j).
\]
After $k$ maps, a value that is not one of the later winners must therefore have been seen in every block, and independence makes this event small enough to sum over an arbitrary countable support.

\begin{lemma}[Bounded expected image size]
\label{lem:main-image}
After $k$ independent maps,
\begin{equation}
 \mathbb E(K_k-1)\leq k-2+\mu_k^k\sum_i p_i^k\leq k-2+k^k.
 \label{eq:main-bounded-image}
\end{equation}
\end{lemma}
\begin{proof}
A label $i$ appears in a block with probability at most $p_i\mu_k$: its probability of appearing is at most its expected number of appearances, and Wald's identity gives that expectation. Moreover,
\[
 I_k\subseteq\{y_2,\ldots,y_k\}\cup(\mathcal S_1\cap A_2\cap\cdots\cap A_k).
\]
The expected size of the intersection is at most $\sum_i(p_i\mu_k)^k$, by block independence. Subtracting one from the image size and applying $\|p\|_k\mu_k\leq k$ proves the claim.
\end{proof}

The exponent $k$ is essential in this step: \emph{intersecting $k$ independent blocks produces the same power sum that controls their expected lengths}. With fewer blocks, the analogous sum $\mu_k^j\sum_ip_i^j$, $j<k$, can grow with the support, as it does on uniform inputs.

A bounded image can still contain several labels. We therefore need each fresh map to merge any two distinct labels with probability bounded below independently of $p$. There is a number $\delta_k>0$, depending only on $k$, such that
\begin{equation}
 \mathbb P(F(x)=F(z))\geq\delta_k\qquad(x\ne z).
 \label{eq:main-pair}
\end{equation}
The bound is uniform in $p$ for the following reason. If $p_x+p_z$ is small relative to $\|p\|_k$, the other labels carry enough $k$th-power mass to produce a collision while $x,z$ remain unseen, and both labels map to that outside winner. Otherwise, one of the two labels has mass comparable to $\|p\|_k$ and, with probability bounded below in terms of $k$, wins while the other remains unseen (\cref{sec:proof-pair-coupling}).

To turn the pair estimate into an image-size bound, fix any $a\in I_m$. After one more map, every value other than $F(a)$ comes from some $x\in I_m\setminus\{a\}$ that did not merge with $a$, so $\mathbb E[K_{m+1}-1\mid I_m]\leq(1-\delta_k)(K_m-1)$. Together with \cref{lem:main-image}, this proves
\begin{equation}
 \mathbb P(K_{k+\ell}>1)\leq (k-2+k^k)(1-\delta_k)^\ell.
 \label{eq:main-forward-tail}
\end{equation}
By the same reversal, the backward composition $G_m$ has the same image-size distribution, and once it is constant, composing it with a further map on the right, $G_m\circ F_{m+1}$, preserves constancy. Hence the backward stopping time $T$ satisfies the same tail bound and
\[
 \mathbb ET\leq k+\frac{k-2+k^k}{\delta_k}.
\]
This gives a finite constant $C_k$ independent of the support. The sharper square-case calculation gives $C_2=691/64$ (\cref{sec:proof-square-constant}).

\subsection{An exact stopped output and its expected cost}
\label{sec:main-exactness-lower}
Having proved termination, we identify the stopped output distribution. Let $\xi\sim q_k$ be independent of all maps, purely for analysis. For every fixed $m$, invariance implies $G_m(\xi)\sim q_k$. On $\{T\leq m\}$, the map $G_m$ is constant and its value is the algorithm's output $Z$. By the coupling inequality,
\[
 \operatorname{TV}(\mathcal L(Z),q_k)\leq\mathbb P(T>m)\longrightarrow0.
\]
Thus $Z$ has law exactly $q_k$. If $L_j$ is the length of the $j$th collision block, then $\{T\geq j\}$ depends only on the previous blocks, so Wald's identity gives
\begin{equation}
 \mathbb EN=\sum_{j\geq1}\mathbb E[L_j\mathbf1\{T\geq j\}]
 =\mu_k\sum_{j\geq1}\mathbb P(T\geq j)=\mu_k\mathbb ET.
 \label{eq:main-cost-identity}
\end{equation}
\textbf{The expected number of blocks $\mathbb ET$ is therefore exactly the price of exactness relative to the first collision.} Counting occurrences within each block and scanning its nonwinning labels gives the dictionary-operation and storage bounds in \cref{thm:power-factory}.

\section{Uniform-input asymptotics}
\label{sec:main-uniform}
The general bounds control the price of exactness $\mathbb ET$ but do not identify its value. We now determine its limit for fixed $k$ on $n$ equally likely labels as $n\to\infty$, writing $T_n,N_n$ for the block and sample counts. On such inputs the first-collision winner already has the right law by symmetry, so $\mathbb ET_n$ is \emph{what our sampler pays over this shortcut for being exact on every input} (\cref{eq:main-cost-identity}).

The labels shared by the blocks decide when the maps coalesce. We apply them in forward order, which preserves the law of the image size at each step (\cref{sec:main-coalescence}). A label in $\mathcal S_1\cap A_2\cap\cdots\cap A_m$ remains a possible output after $m$ maps, since it is in the first image and every later map fixes it. Each block contains order $n^{1-1/k}$ samples, almost all with different labels. A given label therefore lies in one block with probability of order $n^{-1/k}$ and in all $m$ independent blocks with probability of order $n^{-m/k}$, so the expected number of shared labels has order $n^{1-m/k}$. \textbf{This makes $m=k$ the critical step.} For $m<k$, a variance bound shows that many of them survive, preventing coalescence.

At $m=k$, the number of shared labels stays random in the limit. The block lengths divided by $n^{1-1/k}$ converge in distribution to independent variables $W_j$ with $\mathbb P(W_j>x)=e^{-x^k/k!}$. Given these limits, the number of shared labels is asymptotically Poisson with mean $\prod_{j=1}^kW_j$, so the probability that no label is shared tends to $r_k=\mathbb E\exp(-\prod_{j=1}^kW_j)$. With probability tending to one, the image after $k$ maps consists of the shared labels and the last winner, which is not itself shared, so $r_k$ is also the limiting probability of coalescing by step $k$. Otherwise one more map suffices with probability tending to one, because the expected image size is bounded and a fresh map keeps two given labels distinct only with probability $O(n^{-1/k})$. Thus $T_n$ concentrates on $k$ and $k+1$. Together with the tail bound in \cref{eq:main-forward-tail} and the mean block length $\mu_k\sim\kappa_kn^{1-1/k}$, where $\kappa_k=(k!)^{1/k}\Gamma(1+1/k)$, this gives
\[
 \mathbb ET_n\to k+1-r_k,\qquad
 \mathbb EN_n\sim(k+1-r_k)\kappa_kn^{1-1/k}.
\]
\cref{sec:proof-uniform-asymptotics} gives the full proof, and \cref{sec:uniform-finite-boundaries} treats finite $n$ and growing $k$. For squaring, $r_2=1/3$ (\cref{sec:proof-uniform-square}), so the limiting price of exactness is $3-r_2=8/3$.
\begin{proposition}[Uniform-input square cost]
\label{prop:uniform-square}
For $k=2$ and a uniform input on $n$ labels,
\[
 \mathbb P(T_n=2)\to\frac13,\qquad
 \mathbb P(T_n=3)\to\frac23,\qquad
 \mathbb E T_n\to\frac83,\qquad
 \frac{\mathbb E N_n}{\sqrt n}\to\frac83\sqrt{\frac\pi2}.
\]
\end{proposition}

For every $k$, early-abort rejection needs $\mathbb EN_{\mathrm{rej}}\sim2n^{k-1}$ samples on this input (\cref{sec:rejection-details}), so the saving grows with $n$:
\[
 \frac{\mathbb EN_{\mathrm{rej}}}{\mathbb EN_n}
 \sim\frac{2\,n^{k-2+1/k}}{(k+1-r_k)\kappa_k}.
\]
\subsection{Numerical illustration}
\label{sec:experiments}\label{sec:expdetails}
\begin{figure}[t]
\centering
\includegraphics[width=\linewidth]{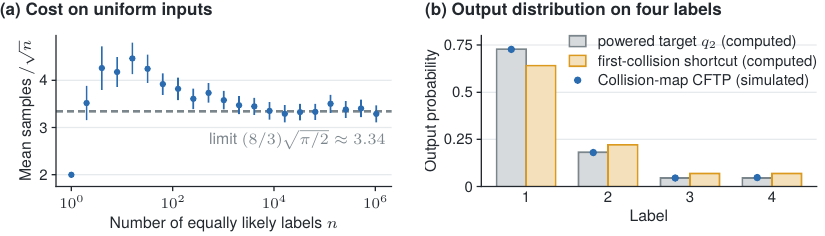}
\caption{\textbf{Cost and output distribution at $k=2$.} (a) The mean number of samples per output on $n$ equally likely labels, divided by $\sqrt n$, approaches the predicted limit. (b) For $p=(1/2,1/4,1/8,1/8)$, the outputs of Collision-map CFTP follow the powered target $q_2=(16,4,1,1)/22$, whereas the first-collision shortcut does not. Error bars show two standard errors and are smaller than the markers in (b).}
\label{fig:validation}
\end{figure}

At $k=2$, \cref{fig:validation} compares finite-size costs with their asymptotic prediction and empirical output frequencies with the target law. For each uniform support $n=2^j$, $j=0,\ldots,20$, we generate 256 independent outputs. At $n=2^{20}$ the mean cost is about 3,400 samples (predicted 3,422), whereas early-abort rejection needs $2n$, about two million, in expectation. We also generate 20,000 independent outputs from $p=(1/2,1/4,1/8,1/8)$. Their frequencies lie within two standard errors of $q_2$, whereas the first-collision shortcut returns label $1$ with probability $0.64$ instead of $0.73$.

\section{Exact sharpening of language-model answers}
\label{sec:llm}
Sharpening the distribution of final answers can improve the reasoning of a fixed language model. Power sampling targets $p^4$ over whole generations and nearly matches reinforcement-learning post-training on MATH500 \citep{karan2026reasoning}, and marginal sharpening targets $q_4$ over answers \citep{marginal2026}. Both need token probabilities and are approximate. Collision-map CFTP is exact and needs no token probabilities, since a sample is one generation and its label is the extracted final answer. We run it unchanged on the same benchmark and compare it with early-abort rejection, the classical exact method that, like ours, needs no probabilities and no list of possible answers (\cref{sec:rejection-details}).

\paragraph{Setup.}
Qwen2.5-7B-Instruct answers the 500 MATH500 problems \citep{hendrycks2021math,lightman2024verify} and the 60 AIME 2024 and 2025 problems, and Qwen2.5-1.5B-Instruct answers MATH500 \citep{qwen2024}, at temperature $1$. The label is the last boxed answer. For each problem we record a pool of independent generations, about 87, 64 and 330, respectively, and sample from it uniformly with replacement. This is an exact IID oracle for the problem's empirical answer distribution, to which all costs refer. Latency is measured with live generation (\cref{sec:llm-details}).

\begin{figure}[t]
\centering
\includegraphics[width=\linewidth]{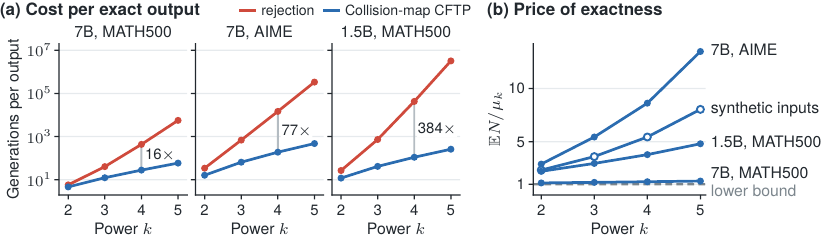}
\caption{\textbf{Exact sharpening of final answers} of Qwen2.5-7B-Instruct (7B) and Qwen2.5-1.5B-Instruct (1.5B). (a) Mean number of generations per exact output, with the ratio of the two methods at $k=4$. (b) Price of exactness $\mathbb EN/\mu_k$ on the median problem, and its median over 24 non-uniform synthetic distributions (hollow, \cref{sec:more-numerics}). No universal exact sampler can go below $1$ (dashed).}
\label{fig:answers}
\end{figure}

\paragraph{Exactness needs far fewer generations than rejection.}
At $k=4$, Collision-map CFTP needs on average 28 generations per exact output for 7B on MATH500, against 436 for rejection, 190 against 14{,}700 on AIME, and 111 against 42{,}500 for 1.5B (\cref{fig:answers}a). The saving comes from problems with \emph{diffuse} answers, whose most frequent answer has probability below $0.3$. Above $0.7$, rejection is slightly cheaper, but an exact hybrid that picks the sampler for each output from the samples of earlier outputs costs on average only 1\% more than the cheaper one (\cref{sec:llm-hybrid}). With live generation at $k=4$, the time to the first exact output is on average 3.0 times shorter than with rejection for 1.5B on 50 MATH500 problems, 4.3 times on the 30 diffuse ones, and 1.9 times for 7B on 40 problems (\cref{sec:llm-latency}).

\paragraph{The price of exactness is small on these inputs.}
By \cref{eq:main-cost-identity}, $\mathbb EN/\mu_k=\mathbb ET$ is what exactness costs beyond the first $k$-fold collision, which every universal exact sampler must wait for (\cref{thm:universal-lower-bound}). For $k=2,\ldots,5$ it is $1.1$ to $1.3$ on the median MATH500 problem for 7B, $2.2$ to $4.8$ for 1.5B, and $2.9$ to $13.5$ on AIME (\cref{fig:answers}b), and its median over 24 non-uniform synthetic distributions is $2.3$ to $8.0$ (\cref{sec:more-numerics}). These values are far below the proven $C_k$, which is $1.3\times10^9$ at $k=5$ (\cref{tab:more-numerics}), and grow on average by a factor of $1.05$ to $1.7$ per unit of $k$, against $2$ on a fair coin (\cref{sec:binary-boundary}).

\paragraph{The outputs pass large-scale tests of exactness.}
One million consecutive outputs for each $k=2,\ldots,5$ on four distributions, one countably infinite, pass 48 tests of fit to $q_k$ and of independence after correction for multiple testing, whereas the fit test rejects the first-collision shortcut in all 12 non-uniform cases (\cref{sec:more-numerics}).

\textit{In summary, Collision-map CFTP pays a small factor over the unavoidable first collision on real answers, and where answers are diffuse it saves orders of magnitude over rejection.}

\section{Discussion and conclusion}\label{sec:discussion}
Exactness is not what makes sample-only powering expensive. Every universal exact sampler must wait until its output label has appeared $k$ times, the biased shortcut of returning the first-collision winner pays exactly that waiting time, and Collision-map CFTP pays it up to a factor depending only on $k$, with a median between $1.1$ and $13.5$ for $k\leq5$ on language-model answers (\cref{sec:llm}). The cost is set by how often labels repeat, $1/\|p\|_k$ on each input, not by how rarely $k$ fresh samples agree.\looseness=-1

For answer-level sharpening this gives a cost model. Provided each generation is mapped to a label by a fixed extraction rule, the sample cost depends on the distribution of final answers, not on the number of generation paths that produce them. Exact transformations also compose: powering independent $q_k$ outputs by an integer $\ell$ gives $q_{k\ell}$. Exact samples can serve as a reference for approximate sharpening methods, as for CALM's batch method in \cref{sec:llm-batch}, and potentially as sharpened targets when a teacher model exposes only its outputs. The sampler also applies to likelihood-free generators such as discrete diffusion language models and simulators (\cref{sec:applications}), and to intractable posteriors in marginal maximum a posteriori estimation \citep{doucet2002same}.

The guarantees concern one exact output from IID samples at a fixed integer power. For this construction the constant grows at least exponentially with $k$, while a gambler's-ruin walk that knows the two labels needs only $k^2$ samples in expectation on a fair coin (\cref{sec:binary-boundary}). The optimal dependence on the power is open. Noninteger powers $\alpha=k+\beta\geq2$ can be sampled exactly by accepting our output $x$ with probability $p_x^\beta$ through a Bernoulli factory \citep{mendo2019}, which is the exact two-stage scheme of CALM \citep{calm2025} with our sampler in its integer stage (\cref{sec:applications}). Open questions include the collision scale for fractional powers, sharing samples across outputs as in batch settings \citep{adrs2015}, and the cost of approximate sampling.
\label{page:main-end}
\FloatBarrier

\subsection*{AI use statement}
We used generative AI tools to help refine hypotheses, check mathematical statements, suggest proof steps, design and implement experiments, generate synthetic data, analyze and interpret results, search the literature, prepare figures, write Lean code, draft parts of the text, and edit the paper, including the proofs. We have reviewed all AI-assisted work, including the correspondence between the Lean formalization and the paper, and checked the reported numbers against the raw outputs. We take full responsibility for the final content.

\subsection*{Ethics statement}
This work studies theoretical sampling algorithms. Its experiments use synthetic distributions and public mathematics benchmarks (MATH500, AIME 2024 and 2025) with openly released language models. No human participants or personal data are involved.

\subsection*{Reproducibility statement}
The sampler, full proofs, and experimental setups are provided in \cref{sec:collision-algorithm,sec:proofs,sec:extensions,sec:experiments,sec:more-numerics,sec:llm-details}. The Lean~4 code and the code for \cref{fig:validation,fig:answers,sec:more-numerics,sec:llm-details} are available at \repolink.

\subsubsection*{Acknowledgments}
This research is supported by the Singapore Ministry of Education Academic Research Fund Tier 1 (T1 251RES2509) and Tier 2 (MOE-T2EP50224-0007 and MOE-T2EP20225-0012).

\begingroup \renewcommand{\bibfont}{\fontsize{8}{10}\selectfont} \setlength{\bibsep}{1.5pt} \raggedright
\nocite{li2026relaxation,li2026practical}

\endgroup

\appendix
\crefalias{section}{appendix}\crefalias{subsection}{subappendix}
\addtocontents{toc}{\protect\setcounter{tocdepth}{2}}
\section*{Appendix contents}
\begingroup
\small
\hypersetup{linktoc=all}
\setlength{\parskip}{0pt}
\makeatletter
\renewcommand{\l@section}[2]{%
  \ifnum\c@tocdepth>\z@
    \vskip 2pt
    {\bfseries\@dottedtocline{1}{0em}{2em}{#1}{#2}}%
  \fi}
\renewcommand{\l@subsection}{\@dottedtocline{2}{1.5em}{2.8em}}
\@starttoc{toc}
\makeatother
\endgroup
\medskip

\section{Complete proofs of the main results}
\label{sec:proofs}

This appendix proves \cref{thm:power-factory,thm:universal-lower-bound,prop:uniform-square}. The uniform limit for general $k$ is proved in \cref{sec:extensions}.

Throughout, $k\geq2$ is fixed, $p$ is a probability distribution on a countable universe $\mathcal{X}$, $S_k=\sum_i p_i^k$, and $a_k=\|p\|_k=S_k^{1/k}>0$. The length of a block includes its final sample, which completes the collision.

\subsection{First-collision cost on countable support}
\label{sec:proof-collision-cost}

\begin{lemma}[Two-sided collision-time bound]
\label{lem:collision-cost}
The $k$-fold collision time $J_k$ is almost surely finite, and
\[
 \frac{(k!)^{1/k}\Gamma(1+1/k)}{a_k}
 \leq\mu_k=\mathbb{E}[J_k]\leq\frac{k}{a_k}.
\]
\end{lemma}
\begin{proof}
Any fixed label of positive probability eventually appears $k$ times, so its $k$th appearance bounds $J_k$ from above almost surely. Independently attach IID rate-one exponential interarrival times to the complete label stream. Poisson marking gives independent label processes of rates $p_i$. Let $\tau_k$ be the first time any process reaches $k$ arrivals. Put
\[
 E_{k-1}(z)=\sum_{r=0}^{k-1}\frac{z^r}{r!},\qquad
 \phi_k(z)=e^{-z}E_{k-1}(z),\qquad
 f_k(z)=-\log\phi_k(z).
\]
Finite-subset independence and continuity of probability for decreasing events give $\mathbb{P}(\tau_k>t)=\prod_i\phi_k(p_it)$. This also covers finite support and zero-mass labels. Direct differentiation and integration yield
\begin{align*}
 f_k'(z)&=\frac{z^{k-1}}{(k-1)!E_{k-1}(z)},\\
 \frac{f_k(z)}{z^k}
 &=\frac{1}{(k-1)!}\int_0^1\frac{u^{k-1}}{E_{k-1}(zu)}\,du.
\end{align*}
The second expression, continuously extended to $z=0$, is decreasing. Moreover $0\leq f_k(z)\leq z^k/k!$. In particular $\sum_i f_k(p_it)\leq (a_kt)^k/k!<\infty$, so the product has a finite logarithm for finite $t$. Because $p_i\leq a_k$, monotonicity gives
\[
 \sum_i f_k(p_it)
 \geq f_k(a_kt)\sum_i\frac{p_i^k}{a_k^k}=f_k(a_kt).
\]
Hence
\[
 \exp\!\left(-\frac{(a_kt)^k}{k!}\right)
 \leq\mathbb{P}(\tau_k>t)\leq\phi_k(a_kt).
\]
The exponential interarrival times are independent of $J_k$, which is determined by labels alone. Tonelli therefore gives $\mathbb{E}[\tau_k]=\mathbb{E}[J_k]$, even before finiteness is known. Integrating the lower survival bound gives $(k!)^{1/k}\Gamma(1+1/k)/a_k$. Each of the $k$ summands in $e^{-a_kt}E_{k-1}(a_kt)$ integrates to $1/a_k$, proving the upper bound.
\end{proof}

The two survival bounds also hold for any subcollection of the label processes, with $a_k$ replaced by its $\ell_k$ norm. \cref{sec:proof-pair-coupling} uses them for the labels outside a given pair.

\subsection{Stationarity of one map}
\label{sec:proof-map-stationarity}

\begin{lemma}[Detailed balance]
\label{lem:map-reversibility}
Let $F$ be the collision map, and let $P(x,y)=\mathbb{P}(F(x)=y)$. Then $q_k(i)=p_i^k/S_k$ is invariant for $P$.
\end{lemma}
\begin{proof}
Work first with distinct positive-mass labels $x,y$. The event $F(x)=y$ requires that $y$ win the block and that $x$ never appear. Before the final $y$, there are $k-1$ copies of $y$ and $c_j\in\{0,\ldots,k-1\}$ copies of each other label $j\notin\{x,y\}$. Only finitely many $c_j$ are nonzero. Every ordering of this prefix is legal: no count can have reached $k$. Writing $|c|=\sum_jc_j$, the number of orderings is $(k-1+|c|)!/((k-1)!\prod_jc_j!)$. Thus
\begin{align*}
 P(x,y)&=p_y^k R_k(x,y),\\
 R_k(x,y)&=
 \sum_{\substack{c\text{ finitely supported}\\
                 c_j\in\{0,\ldots,k-1\},\ j\notin\{x,y\}}}
 \frac{(k-1+|c|)!}{(k-1)!\prod_jc_j!}\prod_jp_j^{c_j}.
\end{align*}
Products here run only over the positive entries of $c$. The coefficient is symmetric in $x,y$. The enumeration is a countable sum of disjoint finite-word events, so it is valid on countable support by nonnegative summation. It is finite when $p_y>0$ since $P(x,y)\leq1$. Consequently
\[
 q_k(x)P(x,y)=\frac{p_x^kp_y^k}{S_k}R_k(x,y)=q_k(y)P(y,x).
\]
Diagonal balance is automatic. The image of every sampled map consists only of sampled, positive-mass labels, so transitions cannot output a zero-mass label. Summing the nonnegative balance identities proves $q_kP=q_k$ on the entire universe.
\end{proof}

\subsection{Finite representation of backward composition}
\label{sec:proof-finite-representation}

\begin{lemma}[Exact default-and-exception update]
\label{lem:finite-representation}
\cref{sec:collision-algorithm} represents $G_m=F_1\circ\cdots\circ F_m$ exactly. Its dictionary is empty if and only if $G_m$ is constant on the positive support, or equivalently on all of $\mathcal X$. Once the dictionary is empty, composing $G_m$ with further (older) maps leaves its constant value unchanged.
\end{lemma}
\begin{proof}
For the first map, $d=y_1$ and $D[x]=x$ for $x\in A_1$ represent $F_1$, with no stored output equal to $d$. Suppose the old representation is exact. For a fresh map $F$ with winner $y$ and nonwinning set $A$, every $x\notin A$ satisfies $(G_m\circ F)(x)=G_m(y)=d'$. Every $x\in A$ instead has output $G_m(x)$, giving precisely the dictionary update displayed in \cref{sec:cftp}.

The default $d'$ is attained at $y$, since $y\notin A$ and $F(y)=y$. The winner is sampled and has positive probability. Every new exception key belongs to $A$, so it too is a sampled, positive-mass label. A nonempty dictionary therefore certifies two distinct outputs attained on the positive support, while an empty dictionary represents a constant function everywhere. Finally, if $G_m$ is constant, $G_m\circ F$ is the same constant for every older map $F$.
\end{proof}

For example, an old default $a$ with the sole exception $b\mapsto b$, followed by a fresh winner $b$ and nonwinning set $\{c\}$ for distinct $a,b,c$, produces new default $b$ and the necessary exception $c\mapsto a$. The key $c$ was absent from the old dictionary, so the update must scan all of $A$.

\subsection{A uniform pair-coalescence bound for each fixed power}
\label{sec:proof-pair-coupling}

Define
\[
 \psi_k(v)=1-e^{-v}E_{k-1}(v),\qquad
 d_k=(1-2^{-k})^{1/k},
\]
and the positive constants
\[
 \delta_k=\min\left\{
 \psi_k(k)\exp\!\left(-\frac{k}{2d_k}\right),\;
 \psi_k(1/4)\exp\!\left(-1-\frac{1}{k!}\right)
 \right\},\qquad \rho_k=1-\delta_k<1.
\]

\begin{lemma}[Pair contraction]
\label{lem:pair-contraction}
For any distinct labels $x,z$ and any $p$, $\mathbb{P}(F(x)\ne F(z))\leq\rho_k$.
\end{lemma}
\begin{proof}
Put $a=a_k$, $s=p_x+p_z$, and $a_{\mathrm{out}}^k=\sum_{i\notin\{x,z\}}p_i^k$. Use the independent Poisson label processes from \cref{lem:collision-cost}.

If $s\leq a/2$, then $a_{\mathrm{out}}^k\geq a^k-s^k\geq a^k(1-2^{-k})$, so $a_{\mathrm{out}}\geq ad_k>0$. At $t=k/a_{\mathrm{out}}$, the outside processes have reached a $k$th occurrence with probability at least $\psi_k(k)$. Independently, neither $x$ nor $z$ has arrived by $t$ with probability $e^{-st}\geq e^{-k/(2d_k)}$. On the intersection, the global winner is an outside label and both $x,z$ are unseen, hence both are sent to that winner.

If $s>a/2$, let $u=\max(p_x,p_z)>a/4$ and $v=\min(p_x,p_z)\leq a$, retaining their associated label names. At $t=1/a$, require at least $k$ arrivals of the $u$ label, no arrival of the $v$ label, and fewer than $k$ arrivals of every outside label. The independent group probabilities are at least $\psi_k(1/4)$, $e^{-1}$, and
\[
 \exp\!\left(-\frac{t^k a_{\mathrm{out}}^k}{k!}\right)
 \geq e^{-1/k!},
\]
respectively. For empty outside support the third probability is one. The $u$ label wins before $t$, the other pair label is unseen, and both map to the $u$ label. The smaller of the two bounds is $\delta_k$, which proves the claim. The same two cases cover labels of zero mass, and ties between Poisson arrivals have probability zero.
\end{proof}

\subsection{Bounded image size and coalescence}
\label{sec:proof-image-contraction}

Let $F_1,F_2,\ldots$ be independent maps applied in forward order, and set
\[
 I_m=\operatorname{im}(F_m\circ\cdots\circ F_1),\qquad K_m=|I_m|.
\]
Each $I_m$ is finite and nonempty because $I_1=\mathcal S_1$.

\begin{lemma}[Independent blocks remove support-size dependence]
\label{lem:bounded-image}
With $b_k=k-2+k^k$, for every integer $\ell\geq0$,
\[
 \mathbb{E}[K_k-1]\leq b_k,\qquad
 \mathbb{E}[K_{k+\ell}-1]\leq b_k\rho_k^\ell.
\]
\end{lemma}
\begin{proof}
Since $F_m(I)\subseteq\{y_m\}\cup(I\cap A_m)$, induction gives
\[
 I_m\subseteq\{y_2,\ldots,y_m\}
       \cup(\mathcal S_1\cap A_2\cap\cdots\cap A_m),\qquad m\geq2.
\]
For any label $i$,
\[
 \mathbb{P}(i\in\mathcal S)
 \leq\mathbb{E}\!\left[\sum_{r=1}^{J_k}\mathbf{1}\{X_r=i\}\right]
 =\sum_{r\geq1}p_i\mathbb{P}(J_k\geq r)=p_i\mu_k.
\]
The equality holds because $\{J_k\geq r\}$ depends only on the first $r-1$ samples. Since $A\subseteq\mathcal S$, block independence and Tonelli imply
\[
 \mathbb{E}|\mathcal S_1\cap A_2\cap\cdots\cap A_k|
 \leq\sum_i(p_i\mu_k)^k=(a_k\mu_k)^k\leq k^k.
\]
There are at most $k-1$ displayed winner labels, yielding the first assertion.

For a finite nonempty set $I$ and any chosen anchor $x\in I$,
\[
 |F(I)|-1\leq\sum_{z\in I\setminus\{x\}}
                     \mathbf{1}\{F(z)\ne F(x)\}.
\]
Conditioning on $I_m$ and using a fresh independent map with \cref{lem:pair-contraction} gives $\mathbb{E}[K_{m+1}-1\mid I_m]\leq\rho_k(K_m-1)$. Iteration proves the second assertion. The sum runs over the finite image, never over the unknown support.
\end{proof}

\begin{lemma}[Finite backward coalescence]
\label{lem:backward-coalescence}
For the number $T$ of blocks used by \cref{sec:collision-algorithm},
\[
 \begin{gathered}
 \mathbb{P}(T>k+\ell)\leq\min\{1,b_k\rho_k^\ell\},\\
 \mathbb{E}[T]\leq k+\frac{b_k}{\delta_k}<\infty.
 \end{gathered}
\]
\end{lemma}
\begin{proof}
For every deterministic $m$, reversing $m$ IID maps preserves their joint law. Thus $G_m=F_1\circ\cdots\circ F_m$ and the forward composition have the same image-cardinality distribution. By \cref{lem:finite-representation}, backward coalescence is absorbing, so $\{T>m\}$ is exactly the event that $G_m$ is not constant. Markov's inequality and \cref{lem:bounded-image} give the tail bound. Summing it yields
\begin{align*}
 \mathbb{E}[T]&=\sum_{m\geq0}\mathbb{P}(T>m)\\
 &\leq k+\sum_{\ell\geq0}\min\{1,b_k\rho_k^\ell\}
 \leq k+\frac{b_k}{1-\rho_k}.
\end{align*}
In particular $T$ is finite almost surely.
\end{proof}

\subsection{Exact stopped output and total work}
\label{sec:proof-exactness-cost}

\begin{proof}[Proof of \cref{thm:power-factory}, except the sharper square constant]
By \cref{lem:backward-coalescence}, the algorithm stops almost surely. Let $Z$ be its output, and let $\xi\sim q_k$ be independent of all maps. For every fixed $m$, \cref{lem:map-reversibility} implies $G_m(\xi)\sim q_k$. On $\{T\leq m\}$, the composition is constant and $G_m(\xi)=Z$. Consequently
\[
 \operatorname{TV}(\mathcal{L}(Z),q_k)
 \leq\mathbb{P}(G_m(\xi)\ne Z)
 \leq\mathbb{P}(T>m)\longrightarrow0.
\]
Hence $Z\sim q_k$.

Successive collision blocks are IID, jointly in their lengths and maps, because each block ends at an almost surely finite stopping index, after which the IID stream starts afresh. Let $L_r$ be the length of block $r$. The algorithm draws this block exactly when $T\geq r$, which depends only on the earlier blocks and is therefore independent of $L_r$. Hence Tonelli gives
\[
 \mathbb{E}[N]
 =\sum_{r\geq1}\mathbb{E}\bigl[L_r\mathbf{1}\{T\geq r\}\bigr]
 =\mu_k\sum_{r\geq1}\mathbb{P}(T\geq r)
 =\mu_k\mathbb{E}[T].
\]
\cref{lem:collision-cost,lem:backward-coalescence} give the asserted bounds with $C_k=k+b_k/\delta_k$. \cref{sec:proof-square-constant} improves this constant for $k=2$.

Counting the labels of block $r$, scanning its nonwinning set, and updating the exceptions take $O(L_r)$ dictionary operations, so the expected number of operations is $O(\mathbb{E}[N])$. The number of stored label entries is at most a constant times the number of samples drawn, so its expected peak is also $O_k(a_k^{-1})$.
\end{proof}

\subsection{The square-case constant}
\label{sec:proof-square-constant}

\begin{lemma}[Nonwinning labels for squaring]
\label{lem:square-exemptions}
For $k=2$, every label belongs to $A$ with probability at most $1/e$, and each distinct pair remains separate under a fresh map with probability at most $\rho=2/e<3/4$.
\end{lemma}
\begin{proof}
If $0<p_i<1$, let $\tau_{-i}$ be the first repeat time among all other label processes. It is finite almost surely and independent of label $i$'s Poisson process. The event $i\in A$ is exactly one $i$ arrival by $\tau_{-i}$. Thus
\[
 \mathbb{P}(i\in A)
 =\mathbb{E}\bigl[p_i\tau_{-i}e^{-p_i\tau_{-i}}\bigr]\leq1/e.
\]
For $p_i=0$ the probability of membership in $A$ is zero, and for $p_i=1$ the map is constant, so the bound remains valid. For distinct $x,z$, their map images differ exactly when at least one belongs to $A$. A union bound gives $2/e$.
\end{proof}

\begin{proof}[Square refinement in \cref{thm:power-factory}]
The two-map image argument gives $\mathbb{E}[K_2-1]\leq(a_2\mu_2)^2\leq4$. Use \cref{lem:square-exemptions} for subsequent contraction, and retain the probability cap in the tail sum:
\begin{align*}
 \mathbb{E}[T]
 &\leq2+\sum_{\ell\geq0}\min\{1,4(2/e)^\ell\}\\
 &\leq2+5+\frac{4(3/4)^5}{1-3/4}
 =\frac{691}{64}<11.
\end{align*}
Combining \cref{eq:main-cost-identity} with $\mu_2\leq2/a_2$ proves the claimed square bound.
\end{proof}

For larger $k$ this argument fails: a label can have between one and $k-1$ arrivals with probability above $1/2$, and the union bound over the pair then exceeds one. This is why \cref{lem:pair-contraction} works with joint events.

\subsection{Universal exactness forces \texorpdfstring{$k$}{k} copies of the output}
\label{sec:proof-universal-lower-bound}

\begin{proof}[Proof of \cref{thm:universal-lower-bound}]
Fix one universal exact algorithm with internal randomness independent of $p$. For a possibly empty history $w=(w_1,\ldots,w_n)$ and a proposed output $i$, let $c_w(i)$ be the probability, over the internal randomness, that the algorithm stops after exactly this history and returns $i$. This probability does not depend on $p$. The history therefore contributes
\[
 c_w(i)\prod_{t=1}^n p_{w_t}
\]
to the probability of returning $i$. Suppose that, for some $p$, the returned label has occurred fewer than $k$ times with positive probability. Since $\mathcal{X}$ and the set of histories are countable, some $i$ and $w$ then have a positive contribution, and $w$ contains only $r<k$ copies of $i$.

Choose a fixed distribution $h$ on $\mathcal{X}\setminus\{i\}$ assigning positive mass to each other label appearing in $w$. If no such label appears, choose any other possible label, available because $|\mathcal{X}|\geq2$. For $0<\varepsilon<1$, define
\[
 p_\varepsilon(i)=\varepsilon,\qquad
 p_\varepsilon(j)=(1-\varepsilon)h_j\quad(j\ne i).
\]
The chosen history contributes $c\varepsilon^r(1-\varepsilon)^{n-r}$ for a constant $c>0$. Exactness for this family instead requires
\[
 \mathbb{P}_{p_\varepsilon}(\text{output}=i)
 =\frac{\varepsilon^k}
 {\varepsilon^k+(1-\varepsilon)^k\sum_j h_j^k}
 =O(\varepsilon^k).
\]
As $\varepsilon\downarrow0$, this contradicts $r<k$, because the contributions of all other histories are nonnegative and cannot cancel it. Therefore, for each fixed $p$, the returned label has appeared at least $k$ times almost surely. Along the same IID stream this implies $N_{\mathcal{B}}\geq J_k$, and taking expectations proves the result.
\end{proof}

The bound still holds when a finite set of at least two possible labels is known in advance, as long as the sampler must be exact for every distribution on this set. Even a point mass then forces $k$ samples. The bound concerns one output at a time. It does not cover approximate samplers, samplers that share samples among several outputs, or samplers with further information about $p$, such as its probabilities or the promise that it is uniform.

\subsection{The uniform-input square limit}
\label{sec:proof-uniform-square}
The following proves \cref{prop:uniform-square}. The functions $\phi_k$ are defined in \cref{sec:proof-collision-cost}, and $K_m$ is the forward image size from \cref{sec:proof-image-contraction}.
\begin{proof}
Write $J_n$ for the length of one block, $\tau_n$ for its Poissonized time, and $\mu_n=\mathbb E J_n$. Then $\mathbb P(\tau_n>\sqrt n\,t)=\phi_2(t/\sqrt n)^n\to e^{-t^2/2}$, and these probabilities are bounded by the integrable $\phi_2(t)$, so dominated convergence gives $\mu_n/\sqrt n\to\sqrt{\pi/2}$. Conditional on the label-determined $J_n$, the Poissonized time is a sum of $J_n$ independent exponential gaps, so $\mathbb E(\tau_n-J_n)^2=\mu_n=O(\sqrt n)$. It follows that $J_n/\sqrt n\Rightarrow W$ with survival $e^{-t^2/2}$.

In a square block, $|\mathcal S|=J_n-1$ and $|A|=J_n-2$. Independent blocks give independent uniform subsets conditional on their sizes $d_1=|\mathcal S_1|$ and $d_2=|A_2|$. For $Z_n=|\mathcal S_1\cap A_2|$,
\[
 \mathbb P(Z_n=0\mid d_1,d_2)
 =\frac{\binom{n-d_1}{d_2}}{\binom n{d_2}}
 =\prod_{j=0}^{d_2-1}\left(1-\frac{d_1}{n-j}\right)
 \longrightarrow e^{-x_1x_2}
\]
whenever $d_j/\sqrt n\to x_j>0$. The logarithm converges uniformly on compact sets of $(x_1,x_2)$, and tightness of the two normalized sizes then gives the unconditional limit $\mathbb E e^{-W_1W_2}$ for independent copies $W_1,W_2$ of $W$.

The second forward image is $(\mathcal S_1\cap A_2)\cup\{y_2\}$ unless $\mathcal S_1\subseteq A_2$. Choosing an anchor in $\mathcal S_1$ bounds this exception's probability by $\alpha_n=\mathbb E|A|/n=O(n^{-1/2})$. Since $y_2\notin A_2$, outside this exception $K_2=Z_n+1$, so $\mathbb P(K_2=1)\to r_2$, where
\[
 r_2=\mathbb E e^{-W_1W_2}
 =\int_0^\infty\!\int_0^\infty xy e^{-(x+y)^2/2}\,dx\,dy
 =\frac16\int_0^\infty u^3e^{-u^2/2}\,du=\frac13.
\]

A fresh map separates a fixed pair with probability at most $\xi_n=2\alpha_n=O(n^{-1/2})$. For sufficiently large $n$, the anchored-image argument and $\mathbb E[K_2-1]\leq4$ give
\[
 \sum_{m\geq3}\mathbb P(T_n>m)\leq\frac{4\xi_n}{1-\xi_n}\longrightarrow0.
\]
Finally, $\mathbb P(T_n=1)=1/n$ and $\mathbb P(T_n\leq2)=\mathbb P(K_2=1)\to1/3$ by fixed-time reversal. The vanishing tail proves the two-point law and $\mathbb E T_n\to8/3$. \cref{eq:main-cost-identity} yields the asserted sample-cost limit.
\end{proof}

\section{Theoretical extensions and dependence on the power}\label{sec:extensions}
This appendix proves the uniform-input limits of \cref{sec:main-uniform} and supports the statements on large powers in \cref{sec:guarantees,sec:discussion}. The guarantees of the main text fix $k$ and allow constants depending on it. We examine this dependence first on two labels, then on large uniform supports at fixed $k$, and finally when $k$ grows with the support size.

\subsection{An unavoidable large-power limitation of this construction}
\label{sec:binary-boundary}

\begin{proposition}[Two-label boundary]\label{prop:two-label-boundary}
Suppose the positive support is $\{a,b\}$, with probabilities $p$ and $1-p$, where $0<p<1$. For \cref{sec:collision-algorithm},
\[
 T\sim\operatorname{Geom}\bigl(p^k+(1-p)^k\bigr),\qquad
 \mathbb E N=\frac{\mu_k}{p^k+(1-p)^k},
\]
where the geometric distribution has support $\{1,2,\ldots\}$. In particular, on the fair two-label law, $\mathbb E T=2^{k-1}$. Thus any bound $\mathbb E N\leq C_k\mu_k$ for this construction over all input laws must have $C_k\geq2^{k-1}$.
\end{proposition}

\begin{proof}
A block that sees both labels fixes the nonwinner and also maps its winner to itself. Its restriction to the positive support is therefore the identity. A block seeing only one label consists of $k$ identical samples and produces a constant map. A block is constant with probability $p^k+(1-p)^k$, independently of the other blocks. Until the first such block, a composition remains the identity on $\{a,b\}$, and the first constant block makes it constant.

By \cref{lem:finite-representation}, the algorithm stops exactly when the composition is constant on the positive support, so labels of zero mass play no role. The number of blocks $T$ is therefore geometric as stated, and \cref{eq:main-cost-identity} gives the expected cost.
\end{proof}

Since $k\leq J_k\leq2k-1$ on two labels, the fair-law cost is $\Theta(k2^k)$. Each early-abort rejection trial has expected length $\ell_k=2+S_2+\cdots+S_{k-1}$, so early-abort rejection costs $\ell_k/S_k$ in expectation. The CFTP-to-rejection cost ratio is $\mu_k/\ell_k>1$ for every nondegenerate two-label law. For $k>2$, this follows from $\mu_k\geq k>\ell_k$, and for $k=2$ from $\mu_2>2=\ell_2$. On the fair law, the exact CFTP costs for $k=2,3,4$ are $5$, $33/2$, and $93/2$, respectively, versus early-abort costs of $4$, $10$, and $22$.

Consequently, very low temperatures, that is, large $k$, remain costly for this construction even though its dependence on the input is optimal for each fixed $k$. The exponential dependence is \emph{a limitation of the collision-map construction}, not a lower bound for every exact sampler. For comparison, on a \emph{known two-label alphabet}, the classical gambler's-ruin walk starts at zero, adds $+1$ for $a$ and $-1$ for $b$, and returns the label of the first boundary hit at $\pm k$~\citep{iyer_markov_notes}. If $h(s)$ is the probability of hitting $+k$ first, then
\[
 h(-k)=0,\quad h(k)=1,\quad
 h(s)=p h(s+1)+(1-p)h(s-1).
\]
For $0<p<1$ and $p\ne1/2$, writing $\rho=(1-p)/p$ gives
\[
 h(0)=\frac{1-\rho^k}{1-\rho^{2k}}
     =\frac{p^k}{p^k+(1-p)^k},
\]
and the fair case has $h(0)=1/2$. At $p=1/2$, the mean absorption time from $s$ is $k^2-s^2$, as follows from the first-step cost recurrence and zero boundary values, so the fair walk started at zero uses $k^2$ samples in expectation. At $p=0$ or $p=1$, the walk stops after $k$ samples and returns the only positive-mass label. The same walk is thus exact for all probability vectors on this known two-label alphabet. It also satisfies \cref{thm:universal-lower-bound}, since reaching a boundary requires at least $k$ occurrences of the returned label.

\subsection{Uniform-input asymptotics for fixed integer powers}
\label{sec:proof-uniform-asymptotics}

\begin{proposition}[Uniform-input asymptotics]
\label{prop:uniform-asymptotic}
Fix an integer $k\geq2$ and let $p$ be uniform on $n$ labels. Write $T_n$ and $N_n$ for the numbers of blocks and samples used by \cref{sec:collision-algorithm}. Let $W_1,\ldots,W_k$ be independent with survival $\mathbb{P}(W_j>x)=e^{-x^k/k!}$ for $x\geq0$, and define
\[
 \kappa_k=(k!)^{1/k}\Gamma(1+1/k),\qquad
 r_k=\mathbb{E}\exp\!\left(-\prod_{j=1}^kW_j\right).
\]
As $n\to\infty$ with $k$ fixed,
\[
 \begin{gathered}
 \mathbb{P}(T_n=k)\to r_k,\qquad
 \mathbb{P}(T_n=k+1)\to1-r_k,\qquad
 \mathbb{E}T_n\to k+1-r_k,\\
 \frac{\mathbb{E}N_n}{n^{1-1/k}}\to(k+1-r_k)\kappa_k.
 \end{gathered}
\]
In particular, $r_2=1/3$ and $\mathbb{E}N_n/\sqrt n\to(8/3)\sqrt{\pi/2}$ for $k=2$.
\end{proposition}

\begin{proof}[Proof of \cref{prop:uniform-asymptotic}]
Write $s_n=n^{1-1/k}$, $J_n$ for the length of one block, $\mu_n=\mathbb{E}J_n$, and $\Lambda_k=\prod_{j=1}^kW_j$, so that $r_k=\mathbb{E}e^{-\Lambda_k}$.

\paragraph{Block lengths and seen sets.}
Use the independent exponential gaps and functions $\phi_k,f_k$ from \cref{lem:collision-cost}. The Poissonized stopping time $\tau_n$ satisfies
\[
 \mathbb{P}(\tau_n>s_nx)
 =e^{-nf_k(xn^{-1/k})}\longrightarrow e^{-x^k/k!},\qquad
 \mathbb{P}(\tau_n>s_nx)\leq\phi_k(x).
\]
Indeed, the lemma's integral identity gives $f_k(z)=z^k/k!+o(z^k)$ at zero and shows that $f_k(z)/z^k$ decreases. Conditional on the label-determined $J_n$, the independent gaps give $\tau_n\sim\operatorname{Gamma}(J_n,1)$. Hence, for integers $r\geq1$,
\[
 \mathbb{E}(\tau_n-J_n)^2=\mu_n\leq ks_n,\qquad
 \mathbb{E}(J_n/s_n)^r
 \leq r\int_0^\infty x^{r-1}\phi_k(x)\,dx<\infty.
\]
The bounds are uniform in $n$. Thus $J_n/s_n\Rightarrow W_1$, and the higher-moment bounds imply convergence of every positive integer moment, in particular $\mu_n/s_n\to \kappa_k$.

Let $D_n=|\mathcal S|$ be the number of distinct labels in a block. Unlike in the square case, $D_n$ can differ from $J_n-1$. The deficit $J_n-D_n$ is at most the number of pairs of samples in the block with the same label. Since $\{J_n\geq t\}$ depends only on the first $t-1$ samples, and sample $t$ matches any given earlier one with probability $1/n$,
\[
 \mathbb{E}(J_n-D_n)
 \leq \frac1n\sum_{t\geq1}(t-1)\mathbb{P}(J_n\geq t)
 =\frac{\mathbb{E}[J_n(J_n-1)]}{2n}
 =O_k(s_n^2/n)=o(s_n).
\]
Consequently, $D_n/s_n$ and $|A|/s_n=(D_n-1)/s_n$ also converge in distribution to $W_1$. Relabeling symmetry makes $\mathcal S$, and separately $A$, a uniform subset conditional on its size. Sets from independent blocks remain independent conditional on their respective sizes, but the winner is not independent of its own nonwinning set. Set $\alpha_n=\mathbb{E}|A|/n\sim \kappa_kn^{-1/k}$.

\paragraph{The image at the critical number of maps.}
For forward composition define
\[
 I_m=\operatorname{im}(F_m\circ\cdots\circ F_1),\qquad
 K_m=|I_m|,\qquad
 \mathcal{B}_m=\mathcal S_1\cap A_2\cap\cdots\cap A_m.
\]
For each deterministic $m$, IID reversal and absorbing coalescence give $\mathbb{P}(T_n>m)=\mathbb{P}(K_m>1)$. The forward images satisfy the exact recursion
\[
 I_m=(I_{m-1}\cap A_m)\cup
 \begin{cases}
  \{y_m\},&I_{m-1}\not\subseteq A_m,\\
  \varnothing,&I_{m-1}\subseteq A_m.
 \end{cases}
\]
Inductively $\mathcal{B}_m\subseteq I_m\subseteq \mathcal{B}_m\cup\{y_2,\ldots,y_m\}$. At step $k$, every element of $I_k\setminus(\mathcal{B}_k\cup\{y_k\})$ is an old winner $y_j\in A_k$, $2\leq j<k$. For each fixed $j\in\{2,\ldots,k-1\}$, $\mathbb{P}(y_j\in A_k)=\alpha_n$ because the last map is fresh, so the union of these events has probability at most $(k-2)\alpha_n$. The new winner $y_k$ is absent from $I_k$ only if $I_{k-1}\subseteq A_k$. Choosing an anchor in the nonempty $I_{k-1}$, measurably from the earlier maps, bounds this probability by $\alpha_n$ as well. Outside these events, $I_k=\mathcal{B}_k\mathbin{\dot\cup}\{y_k\}$, because $y_k\notin A_k$. Therefore
\[
 \mathbb{P}\bigl(K_k-1\neq|\mathcal{B}_k|\bigr)
 \leq(k-1)\alpha_n=O_k(n^{-1/k}).
\]
This accounts for both surviving earlier winners and the event that the new winner is absent from the image.

Condition on $d_1=|\mathcal S_1|$ and $d_j=|A_j|$, $2\leq j\leq k$. For $Z_n=|\mathcal{B}_k|$, independent uniform subsets give the exact falling-factorial moments
\[
 \mathbb{E}[(Z_n)_r\mid d_1,\ldots,d_k]
 =\frac{\prod_{j=1}^k(d_j)_r}{(n)_r^{k-1}},
 \qquad (u)_r=u(u-1)\cdots(u-r+1).
\]
If deterministically $d_j/s_n\to x_j\in(0,\infty)$, these moments tend to $(\prod_jx_j)^r$, since $s_n^k=n^{k-1}$. Bonferroni bounds for $\mathbb{P}(Z_n=0\mid d)$ are the even and odd partial sums of the alternating factorial-moment series divided by $r!$. Taking $n\to\infty$ at each fixed truncation, then increasing the truncation, gives $e^{-\prod_jx_j}$. The bounds are uniform for $d_j/s_n$ in a fixed compact subset of $(0,\infty)^k$. Applying the same argument after independent binomial thinning gives the conditional Poisson law, not just its zero probability. The normalized random sizes converge jointly to the independent $W_j$, and compact truncation therefore yields
\[
 Z_n\Rightarrow Z,\qquad
 Z\mid(W_1,\ldots,W_k)\sim\operatorname{Poisson}(\Lambda_k),\qquad
 \mathbb{P}(K_k=1)\longrightarrow r_k.
\]

\paragraph{Earlier coalescence and the entire later tail.}
For fixed $1\leq m<k$, condition on the analogous $m$ sizes. The intersection $|\mathcal{B}_m|$ has conditional mean
\[
 M_{n,m}=\frac{\prod_{j=1}^m d_j}{n^{m-1}}
 =n^{1-m/k}\prod_{j=1}^m(d_j/s_n)\ \longrightarrow\ \infty
 \quad\text{in probability}.
\]
Two distinct membership indicators in each uniform subset have nonpositive covariance, as do their products across independent subsets. Thus $\operatorname{Var}(|\mathcal{B}_m|\mid d)\leq M_{n,m}$. Conditional Chebyshev, followed by truncation where $M_{n,m}$ is small, gives $\mathbb{P}(|\mathcal{B}_m|\leq1)\to0$. The subset inclusion proves $\mathbb{P}(T_n<k)\to0$.

For distinct fixed labels, their images under a fresh map differ exactly when at least one belongs to $A$. For $n\geq2$ the pair-survival probability is therefore
\[
 \xi_n=2\alpha_n-
 \frac{\mathbb{E}[|A|(|A|-1)]}{n(n-1)}
 \leq2\alpha_n=O_k(n^{-1/k}).
\]
The anchored-image argument of \cref{lem:bounded-image} now gives $\mathbb{E}[K_{m+1}-1\mid I_m]\leq\xi_n(K_m-1)$, while that lemma also supplies $\mathbb{E}[K_k-1]\leq k-2+k^k$. Thus, for large $n$,
\[
 \sum_{m=k+1}^\infty\mathbb{P}(T_n>m)
 \leq(k-2+k^k)\frac{\xi_n}{1-\xi_n}=O_k(n^{-1/k}).
\]
In particular the whole expectation tail vanishes. Together with the previous limits this gives
\[
 \begin{gathered}
 \mathbb{P}(T_n=k)\to r_k,\qquad
 \mathbb{P}(T_n=k+1)\to1-r_k,\\
 \mathbb{E}T_n
 =\sum_{m=0}^{k-1}\mathbb{P}(T_n>m)+\mathbb{P}(T_n>k)
   +\sum_{m=k+1}^\infty\mathbb{P}(T_n>m)
 \longrightarrow k+1-r_k.
 \end{gathered}
\]
These estimates also give uniform integrability of $T_n$: eventually $\xi_n\leq1/2$, and the finitely many smaller $n$ have geometric tails because a block is constant with probability $n^{1-k}>0$.

Finally, \cref{eq:main-cost-identity} and $\mu_n/s_n\to \kappa_k$ give
\[
 \frac{\mathbb{E}N_n}{s_n}=\frac{\mu_n}{s_n}\,\mathbb{E}T_n\longrightarrow(k+1-r_k)\kappa_k.
\]

\paragraph{Constants.}
Write $W_j=(k!E_j)^{1/k}$ for independent $E_j\sim\operatorname{Exp}(1)$. The change of variables $R=\sum_jE_j$, $U_j=E_j/R$ makes $R\sim\operatorname{Gamma}(k,1)$ independent of the uniform-simplex vector $U\sim\operatorname{Dirichlet}(1,\ldots,1)$. Hence
\begin{align*}
 r_k&=\mathbb{E}_U\!\left[
       \left(1+k!\Bigl(\prod_jU_j\Bigr)^{1/k}\right)^{-k}\right]\\
    &=(k-1)!\int_{\substack{u_1,\ldots,u_{k-1}\geq0\\
                            \sum_{j<k}u_j\leq1}}
       \frac{du_1\cdots du_{k-1}}
       {\left[1+k!\bigl(\prod_{j=1}^ku_j\bigr)^{1/k}\right]^k},
       \qquad u_k=1-\sum_{j<k}u_j.
\end{align*}
Using $\min_jE_j\leq(\prod_jE_j)^{1/k}\leq k^{-1}\sum_jE_j$ and the Laplace transforms of $\operatorname{Exp}(k)$ and $\operatorname{Gamma}(k,1)$ gives
\[
 [1+(k-1)!]^{-k}\leq r_k\leq[1+(k-1)!]^{-1}.
\]
For $k=2$, \cref{sec:proof-uniform-square} evaluates $r_2=1/3$, which recovers $\mathbb{E}T_n\to8/3$ and $\mathbb{E}N_n/\sqrt n\to(8/3)\sqrt{\pi/2}$.
\end{proof}

The bounds imply $r_k\to0$, so Stirling's formula gives $(k+1-r_k)\kappa_k\sim k^2/e$ as $k\to\infty$ \emph{after the limit $n\to\infty$ at each fixed $k$}. The next subsection treats finite $n$ and powers that grow with $n$.

\subsection{Finite uniform sources and joint growth}
\label{sec:uniform-finite-boundaries}

\paragraph{An exact finite-size recursion.}
On an exactly uniform positive support of size $n$, let $D$ be the number of distinct labels in one collision block, and write $\pi_d=\mathbb P(D=d)$. Conditional on $D=d$, the nonwinning set $A$ is uniform of size $d-1$. Its complement $B$ within the positive support has size $b=n-d+1$. All of $B$ maps to the winner in $B$, and all other labels are fixed. For an independent current image $I$ of size $m$, let $R=|I\cap B|$ count its values that map to the winner. If $R\geq1$, those $R$ values merge into one; if $R=0$, every value stays fixed. A fresh map therefore gives
\[
 K'=m-\max(R-1,0),\qquad
 R\mid D=d\sim\operatorname{Hypergeom}(n,m,n-d+1).
\]
The resulting nonincreasing cardinal process is Markov: the fresh block is independent, and this transition depends only on $m$. Its kernel is
\[
 P_{m\ell}=\sum_{d=1}^n\pi_d
 \sum_{r=0}^{\min(m,b)}
 \frac{\binom mr\binom{n-m}{b-r}}{\binom nb}
 \mathbf1\{\ell=m-\max(r-1,0)\},\qquad b=n-d+1,
\]
where out-of-range binomial coefficients are zero. It uses the original $n$-label oracle at every state $m$, rather than replacing it by an $m$-label source. First-step analysis gives the exact remaining-map means
\[
 E_1=0,\qquad
 E_m=\frac{1+\sum_{\ell<m}P_{m\ell}E_\ell}{1-P_{mm}}\quad(2\leq m\leq n).
\]
The denominator is positive because a block with $D=1$ is constant and has probability $n^{1-k}$. For $n\geq2$, reversing the order of the maps as in \cref{lem:backward-coalescence} gives $\mathbb ET=E_n$. For $n=1$, the algorithm still draws one block, so $T=1$ and $N=k$. The identity $\mathbb ET=1+\sum_d\pi_dE_d$ covers both cases.

Both input quantities of this recursion have finite coefficient formulas, where $[z^s]$ denotes the coefficient of $z^s$:
\begin{align*}
 \pi_d&=n\binom{n-1}{d-1}
 \sum_{s=d-1}^{(d-1)(k-1)}
 \frac{(k+s-1)!}{(k-1)!\,n^{k+s}}
 [z^s]\left(\sum_{r=1}^{k-1}\frac{z^r}{r!}\right)^{d-1},\\
 \mu_k&=\sum_{j=0}^{n(k-1)}j!n^{-j}[z^j]
 \left(\sum_{r=0}^{k-1}\frac{z^r}{r!}\right)^n.
\end{align*}
For the first, choose the winner and the $d-1$ other observed labels. If their positive counts $r_i$ sum to $s$, the samples before the final one have $(k+s-1)!/((k-1)!\prod r_i!)$ orderings. For $d=1$, the polynomial is one and only $s=0$ contributes. For the second, the $j$th term is the probability that no label has occurred $k$ times among the first $j$ samples, and summing these survival probabilities gives $\mu_k$. The expected cost is again $\mathbb EN=\mu_k\mathbb ET$.

For example, the recursion on the exactly uniform three-label source at $k=2$ gives $\mu_2=26/9$, $\mathbb ET=225/91$, and $\mathbb EN=50/7$. The reduction to image cardinality uses exchangeability of the uniform source. For a nonuniform law, the labels in the image, rather than only their number, affect the next transition.

\paragraph{Powers that grow with the support size.}
The uniform limit above fixes $k$. When $k$ grows with the support size, following a single pair of labels shows that $\mathbb ET$ can grow even faster than the $2^{k-1}$ of the fair coin.

\begin{proposition}[A support-uniform constant must grow faster than $2^k$]
\label{prop:uniform-joint-growth}
Let $T_{n,k}$ be the number of blocks used by \cref{sec:collision-algorithm} on $n$ equally likely labels. Put
\[
 n_k=\lceil e^{9k/25}\rceil,\qquad b=\frac83e^{-1/4}>2.
\]
Then
\[
 \liminf_{k\to\infty}\frac{\mathbb E T_{n_k,k}}{b^k}\geq\frac12.
\]
The same lower bound holds for any $C_k$ such that $\mathbb EN\leq C_k\mu_k$ for this construction at every support size.
\end{proposition}

\begin{proof}
Poissonize the $n$ categories at rate one each, which preserves their uniform arrival-label sequence. Write
\[
 g_k(t)=e^{-t}\frac{t^{k-1}}{(k-1)!},\qquad
 \phi_k(t)=e^{-t}\sum_{r=0}^{k-1}\frac{t^r}{r!}.
\]
Here $g_k$ is the density of a label's $k$th arrival time. For distinct labels $x,y$, let $\delta_{n,k}=\mathbb P(F(x)=F(y))$. Either $x$ wins with $y$ unseen, $y$ wins with $x$ unseen, or another label wins with both unseen. Independence gives, for $n\geq3$,
\begin{align*}
 \delta_{n,k}
 &=2\int_0^\infty g_k(t)e^{-t}\phi_k(t)^{n-2}\,dt\\
 &\quad +(n-2)\int_0^\infty g_k(t)e^{-2t}\phi_k(t)^{n-3}\,dt.
\end{align*}
By exchangeability this probability is the same for every distinct pair. For independent forward maps, a tracked pair consequently has constant conditional merger probability $\delta_{n,k}$ before merging. Its merger time is geometric, and global coalescence cannot occur earlier. Fixed-time reversal transfers the global absorption tails to the backward algorithm, so $\mathbb ET_{n,k}\geq1/\delta_{n,k}$.

Set $a=3/8$, $c=9/25$, and $I(u)=u-1-\log u$. Split the first integral at $ak$ and drop the second integral's $\phi$ factor. Since $\phi$ decreases,
\[
 \delta_{n,k}\leq
 2^{1-k}\mathbb P\{\operatorname{Gamma}(k,1)\leq2ak\}
 +2^{1-k}\phi_k(ak)^{n-2}+(n-2)3^{-k},
\]
where the gamma law has rate one. Its lower-tail Chernoff bound gives $\mathbb P\{\operatorname{Gamma}(k,1)\leq(3/4)k\}\leq e^{-kI(3/4)}$. Thus the first term is at most $2e^{-\gamma k}$, with $\gamma=\log(8/3)-1/4$.

For the middle term, the Poisson mass at $k$ and the elementary integral bound $k!\leq e k(k/e)^k$ imply
\[
 1-\phi_k(ak)\geq e^{-ak}\frac{(ak)^k}{k!}
 \geq\frac{e^{-kI(a)}}{e k}.
\]
For $n=n_k$ and $k\geq4$, $n-2\geq e^{ck}/2$. Hence
\[
 \phi_k(ak)^{n-2}\leq
 \exp\!\left(-\frac{e^{\beta k}}{2e k}\right),\qquad
 \beta=\frac{197}{200}-\log\frac83>0.
\]
This is smaller than every exponential in $k$. Finally, $(n-2)3^{-k}\leq e^{-\eta k}$, where $\eta=\log3-9/25>\gamma$. Therefore $\delta_{n_k,k}\leq(2+o(1))e^{-\gamma k}$, proving the claim because $b=e^\gamma$. The strict inequalities used above follow from $\sum_{r=0}^4(197/200)^r/r!>8/3$, $\log(9/8)>15/128>11/100$, and $\log(4/3)>1/4$.
\end{proof}

How fast the worst-case $\mathbb ET$ of our construction grows with $k$, and what dependence on $k$ is optimal among all universal exact samplers, remain open.

\section{Connections to exact distribution transformations}
\label{sec:baseline-details}
This appendix supports the comparisons with prior work in \cref{sec:intro,sec:llm}. \cref{sec:sampling-connections} compares Collision-map CFTP with other exact-sampling frameworks, above all Dice Enterprise. \cref{sec:rejection-details} derives the cost of early-abort rejection, and \cref{sec:applications} discusses applications and extensions.

\subsection{Connections to other exact-sampling frameworks}
\label{sec:sampling-connections}
To place our result among exact distribution transformations, we compare what information each method uses, which distribution it targets, and what it guarantees. Methods for detecting coalescence in CFTP are established \citep{propp1996,propp1998,murdoch1998,huber2004}; here the task is to construct maps from samples and bound their coalescence cost independently of the input. Perfect sampling includes methods with different coupling and execution requirements. \citet{fill1998} and \citet{fill2000} develop rejection-based alternatives, while read-once CFTP avoids repeated access to the same random inputs \citep{wilson2000}. Dominated CFTP handles spatial point processes using a dominating process \citep{kendallmoller2000}. The relationship between backward coupling and uniform ergodicity is studied by \citet{fosstweedie1998}. Our algorithm uses independent collision blocks and an explicit finite-image representation, and its cost bound is proved directly for that representation, rather than inferred from a generic perfect-sampling guarantee.

\paragraph{Dice Enterprise.}
Dice Enterprise \citep{morina2022} is the closest exact framework. It writes a rational target as a \emph{ladder} of monomials in the unknown face probabilities of a die with $n$ known faces and runs CFTP on a Markov chain over the ladder. Specialized to $p_i^k/\sum_jp_j^k$, three parts of the construction depend on $n$. First, the initial monomials $p_i^k$ have exponent vectors at pairwise $L_1$ distance $2k$, so the ladder is not connected \citep[Definition~2.2]{morina2022} until it is augmented to degree at least $2k-1$; augmenting it $k-1$ times gives $n\binom{n+k-2}{k-1}$ states. Second, each step uses one roll and moves to a neighboring monomial \citep[Propositions~3.4 and~3.6]{morina2022}. For more than two faces this update is not necessarily monotone, so CFTP must in general follow every ladder state, and a $k$-fold repeat is assembled roll by roll, whereas a collision block uses a repeat anywhere among its samples. Third, the general running-time bound \citep[Proposition~3.10]{morina2022} is the waiting time for $2d$ consecutive rolls of one face on a degree-$d$ ladder, which is at least $n^{4k-2}-1$ rolls on a fair die when $d\geq2k-1$. This is an upper bound on the cost, not a lower bound, and it does not rule out other specializations.

We also ran the authors' R implementation of Dice Enterprise, taking in each setting the cheapest of up to three ladder augmentations, with 1{,}000 outputs per run, against 100{,}000 outputs of our sampler. Dice Enterprise used more samples per output than Collision-map CFTP in 31 of 32 settings, by factors from 1.07 to 5.6. In the remaining setting, a fair coin at $k=4$, the two costs agree within Monte Carlo error. The 32 settings are fair dice with 2 to 12 faces and three skewed dice at $k=2$ and $3$, and the five dice with at most four faces at $k=4$; Dice Enterprise did not finish on the 12-faced die at $k=3$. Over fair dice with $n\leq12$ faces, its cost grew like $n^{0.87}$ at $k=2$ and $n^{1.66}$ at $k=3$, close to the $n$ and $n^2$ of rejection, whereas ours grows like $n^{1/2}$ and $n^{2/3}$ (\cref{thm:power-factory}). \Cref{tab:dice-contrast} contrasts the two approaches.\par

\begin{table}[h]
\centering\small
\caption{Dice Enterprise specialized to $q_k$, and Collision-map CFTP.}
\label{tab:dice-contrast}
\begin{tabular}{@{}p{0.22\linewidth}p{0.35\linewidth}p{0.35\linewidth}@{}}
\toprule
 & Dice Enterprise & Collision-map CFTP\\
\midrule
Alphabet & known and finite & unknown, possibly countably infinite\\
State space & $n\binom{n+k-2}{k-1}$ ladder states & labels observed so far\\
One step uses & one roll & one collision block\\
Coalescence test & all states tracked when $n>2$ & empty exception dictionary\\
Cost guarantee & depends on $n$ & at most $C_k\mu_k$ on every input\\
Lower bound & none & matching on every input (\cref{thm:universal-lower-bound})\\
\bottomrule
\end{tabular}
\end{table}

Noninteger powers need other tools, because they have no direct analogue of the stopping rule that waits for a label's $k$th occurrence. Bernoulli factories can simulate some noninteger power functions using power-series constructions \citep{mendo2019}. For multivariate rational transformations, which include integer powers, a restriction to finite automata changes what is possible \citep{lemeschneider2026}.

Streaming algorithms also sample in proportion to powers, but to powers of empirical counts. Frequency-moment sketches summarize empirical count vectors \citep{alon1999}, and $L_p$ samplers target coordinate probabilities proportional to powers of those counts \citep{jayaram2021,jayaram2022}. Even exact sampling from a finite empirical frequency vector does not in general give an exact sample from the corresponding power of the population probabilities. Our target is the latter, and the resource we bound is the number of source samples. At the level of scalar estimation, collision statistics govern the estimation of power sums and R\'enyi entropy \citep{obremski2017,crouch2016,li2026magicmpemba,li2026magicq}. Estimating integer-order R\'enyi entropy on $n$ labels needs order $n^{1-1/k}$ samples \citep{acharya2017}. Our result identifies the necessary and sufficient scale for exact powering on each input as $1/\|p\|_k$.

Bernoulli races permit resampling with intractable particle weights in sequential Monte Carlo \citep{schmon2019}. They share the principle of replacing unavailable probabilities with random experiments. Here the experiments are whole collision blocks, and the output distribution is determined by a reversible random-map kernel.

\subsection{Rejection based on identical samples}\label{sec:rejection-details}
CALM's exact likelihood-free sampler at temperature $1/k$ draws $k$ samples at once and restarts unless all are identical, so its expected cost is $k/S_k$ \citep[Algorithm~1 and Theorem~2]{calm2025}. Our comparisons use the stronger early-abort version, which draws each group one sample at a time and abandons it at the first mismatch with its initial label. A successful group has $k$ copies of label $i$ with probability $p_i^k$, so the accepted label has law $q_k$. With $S_j=\sum_i p_i^j$, the mean trial length is $2+\sum_{j=2}^{k-1}S_j$, and the success probability is $S_k$. The renewal equation for the expected total cost $\mathbb EN_{\mathrm{rej}}$ gives
\[
 \mathbb EN_{\mathrm{rej}}=2+\sum_{j=2}^{k-1}S_j+(1-S_k)\,\mathbb EN_{\mathrm{rej}},
 \qquad \mathbb EN_{\mathrm{rej}}=\frac{2+\sum_{j=2}^{k-1}S_j}{S_k}.
\]
The sum is empty at $k=2$. On $n$ equally likely labels, $S_j=n^{1-j}$ and $\mathbb EN_{\mathrm{rej}}=n^{k-1}(2+\sum_{j=2}^{k-1}n^{1-j})\sim2n^{k-1}$ as $n\to\infty$. Early-abort rejection and Collision-map CFTP have the same target and see only samples. The difference in cost comes from the matches between samples that rejection discards.

\subsection{Sampling interfaces and applications}\label{sec:applications}
A powered marginal differs from a powered distribution over latent paths. If $Y=g(\omega)$ is a fixed discrete observable of a random execution $\omega$, then $p_i=\mathbb P(g(\omega)=i)$ sums over the preimage $g^{-1}(i)$. Applying the present algorithm to independent $g(\omega)$ samples powers these sums. Powering the path probabilities before applying $g$ generally gives a different law. This distinction is relevant to probabilistic programming and inference over generated text \citep{dohan2022cascades,lew2023smc,zhao2024twisted,liu2026router}. Powering a marginal posterior that cannot be evaluated is also used for marginal maximum a posteriori estimation \citep{doucet2002same}.

For language models, full-sequence power samplers use Markov chain, sequential Monte Carlo, or autoregressive constructions \citep{karan2026reasoning,azizi2026powersmc,ji2026scalable,zhou2026cutting}. Marginal sharpening explicitly targets aggregated answers \citep{marginal2026}. CALM has the closest access model to ours \citep{calm2025}. Its generative head is likelihood-free, so CALM develops temperature sampling from a black-box sampler, with an exact group-rejection stage for the integer part of the inverse temperature and a Bernoulli-factory stage for the fractional part \citep{mendo2019}. Noting that agreement becomes very unlikely at low temperatures, CALM concludes that ``a more sample-efficient approximate algorithm is therefore needed'' \citep[Section~5.2]{calm2025} and proposes a batch approximation. The approximation draws a batch of samples and chooses among labels seen at least $k$ times, with weights equal to their numbers of matching $k$-subsets, falling back to smaller multiplicities when no label reaches $k$. CALM proves that it is consistent as the batch size grows and notes that it is biased for every finite batch, which \cref{sec:llm-batch} measures on language-model answers. The batch method already exploits matches across samples, the idea behind our construction. Our sampler keeps exactness at the collision scale for temperatures $1/k$ with integer $k$, and it could replace the rejection sampler in the integer stage of CALM's scheme. Self-consistency and semantic uncertainty also operate on aggregated outcomes, but have selection or uncertainty objectives rather than the exact transformed law studied here \citep{wang2023selfconsistency,chen2023universal,kuhn2023semantic,farquhar2024semantic}. Aggregating sampled answers also underlies inference-time computation \citep{snell2025scaling}.

Our sampler needs neither scores nor densities. Discrete diffusion language models typically provide likelihoods only through variational bounds or Monte Carlo estimates of them \citep{lou2024sedd,mdlm2024,nie2025llada}; a method using only their samples avoids these estimates. High-accuracy diffusion samplers use score information to control approximation error \citep{chen2026highaccuracy}, whereas our sampler turns independent discrete outputs into exact samples from a specified target.

\paragraph{Several outputs and noninteger powers.}
Our sampler extends to both without losing exactness. A run ends at a stopping time, so samples left over from it, for example from a batch, are fresh IID samples for the next run, and successive outputs are independent. When dependent outputs are acceptable, as in Monte Carlo averages, one exact output can also be continued forward. Applying the map of a fresh block to it gives another output with law $q_k$ (\cref{lem:map-reversibility}) at the cost of one block instead of $\mathbb ET$ blocks. For a noninteger power $\alpha=k+\beta$ with $0<\beta<1$, CALM's two-stage scheme accepts an exact output $x\sim q_k$ with probability $p_x^\beta$. The Bernoulli factory of \citet{mendo2019} decides this by comparing fresh samples with $x$ and needs $p_x^{\beta-1}$ of them on average. With $S_a=\sum_ip_i^a$, an output is accepted with probability $S_\alpha/S_k$, so the expected cost is $(S_k\,\mathbb EN+S_{\alpha-1})/S_\alpha$. On $n$ equally likely labels this is of order $\max\{n^{\alpha-k+1-1/k},n\}$, compared with $n^{\alpha-1}$ when the integer stage uses rejection.

\section{Formal verification in Lean~4}
\label{sec:lean-verification}
Every theorem, lemma, and proposition in this paper is formally verified in Lean~4 with Mathlib \citep{moura2021lean,mathlib2020}. The verified results fall into four groups.
\begin{itemize}[leftmargin=*,itemsep=2pt]
\item \textbf{Exactness and cost.} \cref{thm:power-factory}, including the square constant $C_2=691/64$ (\cref{lem:square-exemptions}) and the bounds on dictionary operations and storage. Its proof uses the collision-time bounds (\cref{lem:collision-cost}), detailed balance (\cref{lem:map-reversibility}), the finite representation (\cref{lem:finite-representation}), pair contraction (\cref{lem:pair-contraction}), and the image and coalescence bounds (\cref{lem:main-image,lem:bounded-image,lem:backward-coalescence}).
\item \textbf{Lower bound.} \cref{thm:universal-lower-bound} for universal exact samplers, and the fact that \cref{sec:collision-algorithm} is one.
\item \textbf{Uniform inputs.} \cref{prop:uniform-square,prop:uniform-asymptotic}, namely the limiting law of the number of blocks, its mean, and the sample-cost coefficient.
\item \textbf{Dependence on the power.} \cref{prop:two-label-boundary,prop:uniform-joint-growth}.
\end{itemize}
Several unnumbered calculations are also verified, including the bias of the first collision (\cref{sec:first-winner}), the finite uniform recursion (\cref{sec:uniform-finite-boundaries}), the cost of early-abort rejection (\cref{sec:rejection-details}), and the fair-coin costs (\cref{sec:binary-boundary}). The Lean development contains no unfinished proofs (\texttt{sorry}) and uses only Lean's standard axioms \texttt{propext}, \texttt{Classical.choice}, and \texttt{Quot.sound}.

\section{Measured cost and output law on synthetic inputs}
\label{sec:more-numerics}
\Cref{sec:experiments} checks the cost at $k=2$ on uniform inputs. This appendix measures the price of exactness on non-uniform inputs and for powers up to $k=8$, and it tests the output law at scale. It supplies the synthetic medians and the exactness tests of \cref{sec:llm}. The measured quantity is $\mathbb EN/\mu_k$, the expected number of samples divided by the lower bound of \cref{thm:universal-lower-bound}. By \cref{eq:main-cost-identity} it equals the expected number of collision blocks, $\mathbb ET$.

\paragraph{Inputs.} We use 39 distributions in six families.
\begin{itemize}[leftmargin=*,itemsep=1pt]
\item Uniform on $n$ labels, for $n\in\{2,3,4,5,8,10,16,32,64,128,256,1024,4096,2^{16},2^{20}\}$.
\item Zipf, $p_i\propto i^{-s}$ on $n\in\{64,10^4\}$ labels, for $s\in\{0.5,1,1.5,2\}$.
\item Heavy head: one label of mass $h\in\{0.5,0.8,0.95\}$, with the remaining mass spread uniformly over $10^3$ or $10^5$ labels.
\item Answer-like: one or two frequent labels, with masses $0.8$, $(0.4,0.2)$ or $0.15$, followed by a Zipf tail with $s=1$ on 200, 500 or 5{,}000 labels.
\item Dyadic with $L\in\{4,8,12\}$ levels: level $l=0,\ldots,L-1$ has $2^l$ labels of mass $1/(L2^l)$ each.
\item Geometric on the countably infinite support $\{0,1,2,\ldots\}$, with $p_i=m^{-1}(1-m^{-1})^i$ for $m\in\{2,8,64,512\}$.
\end{itemize}
Every distribution is run at $k=2,\ldots,6$, and the 14 distributions with at most 64 labels also at $k=7$ and $8$. This gives 223 pairs of a distribution and a power. Each pair uses 10{,}000 independent outputs, or between 200 and 10{,}000 when a fixed sample budget is reached first (33 pairs). Every 95\% confidence interval has a half-width below $3.2\%$ of its mean. The lower bound $\mu_k=\mathbb E\tau_k$ is computed by numerically integrating $\mathbb P(\tau_k>t)=\prod_i\mathbb P(\operatorname{Poisson}(p_it)<k)$, the survival function of the Poissonized first collision of \cref{sec:block-length}. On the uniform inputs with at most 32 labels, the measurements agree with the exact recursion of \cref{sec:uniform-finite-boundaries}.

\paragraph{Results.} \Cref{tab:more-numerics} reports the median of $\mathbb EN/\mu_k$ within each family, the largest value among all 39 distributions, the limit for large uniform inputs, and the proven bound.

\begin{table}[ht]
\centering
\small
\caption{Measured price of exactness, $\mathbb EN/\mu_k=\mathbb ET$, on 39 distributions. Family rows give medians; parentheses give the number of distributions for $k\leq6$ and, after the semicolon, for $k\geq7$. A dash marks powers that were not run. The proven bound is $C_2=691/64$ (\cref{sec:proof-square-constant}) and, for $k\geq3$, $k+b_k/\delta_k$ with $b_k=k-2+k^k$ (\cref{lem:backward-coalescence}).}
\label{tab:more-numerics}
\begin{tabular}{@{}lrrrrrrr@{}}
\toprule
 & $k=2$ & $3$ & $4$ & $5$ & $6$ & $7$ & $8$\\
\midrule
Heavy head (6) & 1.37 & 1.49 & 1.58 & 1.67 & 1.74 & -- & --\\
Answer-like (3) & 2.34 & 3.60 & 5.29 & 7.86 & 11.7 & -- & --\\
Zipf (8; 4) & 2.57 & 3.83 & 5.45 & 7.55 & 10.6 & 14.8 & 21.0\\
Dyadic (3; 1) & 2.96 & 5.14 & 8.10 & 12.2 & 17.9 & 26.4 & 39.3\\
Geometric (4) & 2.84 & 5.29 & 10.3 & 21.3 & 41.2 & -- & --\\
Uniform (15; 9) & 2.84 & 5.27 & 11.0 & 22.5 & 45.7 & 120 & 270\\
\midrule
All non-uniform (24; 5) & 2.33 & 3.60 & 5.44 & 8.03 & 11.9 & 20.3 & 29.7\\
Largest of all 39 & 3.06 & 6.80 & 15.2 & 32.9 & 71.8 & 154 & 324\\
Uniform, $n\to\infty$ (\cref{prop:uniform-asymptotic}) & 2.67 & 3.91 & 5.00 & 6.00 & 7.00 & 8.00 & 9.00\\
Proven bound $C_k$ & 10.8 & 4.2e4 & 5.5e6 & 1.3e9 & 4.6e11 & 2.3e14 & 1.5e17\\
\bottomrule
\end{tabular}
\end{table}

\begin{itemize}[leftmargin=*,itemsep=2pt]
\item \textbf{The proven bound is far above the measured cost.} For $k\leq5$ the largest measured value is $32.9$, against $C_5\approx1.3\times10^9$. For $k\geq3$ the gap comes from the merging probability of \cref{lem:pair-contraction}, whose factor $\psi_k(1/4)$ falls rapidly as $k$ grows, and from the image bound $b_k\approx k^k$.
\item \textbf{The cost depends on the shape of the input.} It is smallest when one label dominates: at most $2.02$ on heavy-head inputs for $k\leq6$. The largest values all occur on uniform inputs with 10 to 32 labels and roughly double with each unit of $k$, in line with \cref{prop:uniform-joint-growth}. Even on the input with the largest value for each $k$, our sampler is cheaper than early-abort rejection, by a factor of 29 at $k=5$ and $2.0\times10^6$ at $k=8$. The medians of the geometric family grow at a similar rate. Over all 24 non-uniform distributions, the median grows about $1.5$ times per unit of $k$ for $k\leq6$.
\item \textbf{Comparison with rejection.} Early-abort rejection (\cref{sec:rejection-details}) has the lower expected cost in about 40 of the 223 pairs. All of them are on distributions with at most five effective labels, $1/\sum_ip_i^2\leq5$, such as the fair coin or a single label of mass $0.8$ or $0.95$. There our sampler costs up to about $2.6$ times as much for $k\leq5$ and about $4.3$ times for $k\leq8$, both on the fair coin. At $k=5$, for example, it needs 121 samples on average, against 46 for rejection. In the other pairs our sampler is cheaper, by factors of up to $613$ at $k=2$ and $1.9\times10^{18}$ at $k=5$, both on the uniform input with $2^{20}$ labels.
\end{itemize}
\paragraph{Output law.}
\Cref{thm:power-factory} proves exactness, and the following tests check the implementation. For each $k=2,\ldots,5$ we drew one million consecutive outputs on each of four distributions: uniform on three labels, Zipf with exponent $1$ on eight labels, the four-label distribution of \cref{fig:validation}, and the geometric distribution $p_i=2^{-(i+1)}$ on $\{0,1,2,\ldots\}$, whose labels from $8$ on form one cell in the tests. In each of these 16 settings, Pearson's chi-square test compares the output frequencies with $q_k$, pooling cells with expected count below $5$, and two tests check the independence of consecutive outputs: a chi-square test on disjoint pairs and a permutation test (999 permutations) on overlapping pairs. \textbf{None of the 48 tests rejects at level $0.05$ after Holm's correction} \citep{holm1979}. The same fit test applied to one million outputs of the first-collision shortcut rejects in all 12 settings with a non-uniform input, which shows that the tests can detect a bias of this size. On the uniform input the shortcut is unbiased by symmetry.

\paragraph{Running time.}
In a compiled implementation on one CPU core, the median time per sample over the 223 pairs is about $0.1\,\mu$s, including the time to draw the sample from the simulated source. \textbf{The sampler's own work is therefore negligible whenever a sample costs more than this, as a language-model generation does} (\cref{sec:llm-latency}).

\section{Protocol and additional results for language-model answers}
\label{sec:llm-details}
This appendix supports \cref{sec:llm}. It specifies the generations, the answer labels and the sample oracle behind \cref{fig:answers} (\cref{sec:llm-protocol}) and breaks the costs down by how concentrated the answers are (\cref{sec:llm-costs}). It then reports the latency runs (\cref{sec:llm-latency}), the exact hybrid of our sampler and rejection (\cref{sec:llm-hybrid}), and the bias of approximate samplers on the same answers (\cref{sec:llm-batch}). \textbf{The saving over rejection comes from problems with diffuse answers, and CALM's batch method remains biased even when it uses more generations per output than our exact sampler.}

\subsection{Generations, labels, and the sample oracle}
\label{sec:llm-protocol}
\paragraph{Models and data.}
We use Qwen2.5-7B-Instruct and Qwen2.5-1.5B-Instruct \citep{qwen2024}, served with vLLM \citep{kwon2023vllm}. The 7B model answers the 500 MATH500 problems \citep{hendrycks2021math,lightman2024verify} and the 30 problems of each of AIME 2024 and AIME 2025, and the 1.5B model answers MATH500. The user message is ``Can you solve the following math problem? [problem] Please reason step by step, and put your final answer within \texttt{\textbackslash boxed\{\}}.'', following the answer request of \citet{karan2026reasoning}, after the system message ``You are a helpful assistant.'' in the model's chat template. Sampling uses temperature $1$, with no top-$p$, top-$k$ or repetition adjustment, and at most 2{,}048 new tokens on MATH500 and 4{,}096 on AIME. Every generation is a separate request with its own random seed, so the generations for a problem are independent.

\paragraph{Labels.}
The label of a generation is the content of its last \texttt{\textbackslash boxed\{\}} after a fixed normalization, which applies Unicode normalization, removes whitespace, spacing commands and \texttt{\textbackslash left}/\texttt{\textbackslash right}, and writes integers, decimals and simple fractions as reduced fractions. Generations without a boxed answer or cut off at the token limit all receive one shared label. Two labels collide when they are equal as strings, so equivalent answers written differently remain different labels. This changes which answer distribution is sharpened, but not the exactness of the sampler.

\paragraph{Sample oracle and costs.}
For each problem we recorded a pool of generations: 86 or 87 per MATH500 problem and 64 per AIME problem for the 7B model, 47{,}296 in total, and 327 or 328 per problem for the 1.5B model, 163{,}648 in total. Drawing uniformly with replacement from a pool is an exact IID oracle for the problem's empirical answer distribution $\hat p$, so the costs, the target $q_k(\hat p)$ and the lower bound $\mu_k(\hat p)$ all refer to $\hat p$. For each problem and each $k=2,\ldots,5$ we ran Collision-map CFTP for 10{,}000 outputs, or for at least 200 outputs when a budget of $10^6$ samples was reached first, and computed the expected cost of early-abort rejection exactly from $\hat p$ with the formula of \cref{sec:rejection-details}. The lower bound $\mu_k(\hat p)$ is computed as in \cref{sec:more-numerics}. We group problems by the probability $\hat p_{\max}$ of their most frequent answer into diffuse ($\hat p_{\max}<0.3$), intermediate, and concentrated ($\hat p_{\max}>0.7$) problems.

\subsection{Costs by answer concentration}
\label{sec:llm-costs}
\Cref{tab:llm-costs} breaks down the costs of \cref{fig:answers}a. At $k=4$, our sampler needs 26 times fewer generations than rejection on the diffuse MATH500 problems of the 7B model and 440 times fewer on those of the 1.5B model. On concentrated problems rejection is up to about 10\% cheaper, so on the median MATH500 problem of the 7B model, which is concentrated, the two methods cost about the same. The mean saving therefore comes from a minority of diffuse problems, and so does its uncertainty: the 95\% bootstrap interval over problems is $[23.5,33.2]$ for our mean of 28.1 at $k=4$ on 7B MATH500, and $[171,884]$ for the rejection mean of 436.

\begin{table}[ht]
\centering
\small
\caption{Mean number of generations per exact output on each problem's empirical answer distribution, Collision-map CFTP / early-abort rejection. Diffuse and concentrated problems have $\hat p_{\max}<0.3$ and $\hat p_{\max}>0.7$; the number of problems is in parentheses.}
\label{tab:llm-costs}
\begin{tabular}{@{}llrrrr@{}}
\toprule
Model, data & Problems & $k=2$ & $k=3$ & $k=4$ & $k=5$\\
\midrule
7B, MATH500 & all (500) & 4.67 / 5.80 & 12.4 / 40.7 & 28.1 / 436 & 59.3 / 5{,}640\\
 & diffuse (46) & 16.5 / 29.7 & 63.5 / 367 & 173 / 4{,}570 & 410 / 60{,}900\\
 & concentrated (343) & 2.36 / 2.26 & 3.79 / 3.53 & 5.37 / 4.91 & 7.14 / 6.45\\
7B, AIME & all (60) & 16.2 / 34.4 & 65.3 / 687 & 190 / 14{,}700 & 477 / $3.34\times10^5$\\
1.5B, MATH500 & all (500) & 12.0 / 26.9 & 41.8 / 734 & 111 / 42{,}500 & 260 / $3.19\times10^6$\\
 & diffuse (195) & 22.1 / 59.9 & 88.6 / 1{,}860 & 250 / $1.09\times10^5$ & 609 / $8.19\times10^6$\\
 & concentrated (137) & 2.99 / 2.76 & 5.03 / 4.50 & 7.36 / 6.59 & 10.0 / 9.13\\
\bottomrule
\end{tabular}
\end{table}

The price of exactness on the median problem, plotted in \cref{fig:answers}b, is $1.12$, $1.18$, $1.24$ and $1.30$ for $k=2,\ldots,5$ on 7B MATH500, $2.21$, $2.95$, $3.78$ and $4.80$ on 1.5B MATH500, and $2.89$, $5.44$, $8.61$ and $13.5$ on 7B AIME. The same ratio for rejection on the 1.5B answers is $2.45$, $4.51$, $8.59$ and $16.9$. Fitted on a log scale, it grows by a factor of $1.9$ per unit of $k$, against $1.3$ for our sampler.

\subsection{Latency with live generation}
\label{sec:llm-latency}
\paragraph{Protocol.}
Before the runs, we chose problems by the concentration of their recorded answers, to cover diffuse, intermediate and concentrated ones: 50 MATH500 problems for the 1.5B model (30 diffuse, 10 intermediate, 10 concentrated) and 40 problems for the 7B model (25 from MATH500 and 15 from AIME; 22 diffuse, 12 intermediate, 6 concentrated). Each model ran on one NVIDIA RTX A5000 GPU. New generations arrive in batches of 32 independent requests. Every sampler reads this common stream in request order, uses each generation at most once, and carries unused generations over to its next output. Both methods at each $k=2,\ldots,5$ read the same stream, so each problem gives a paired comparison. A problem stops when both samplers at $k=4$ have three outputs, or at a time cap of 300 seconds for the 1.5B model and 480 seconds for the 7B model. The time of an output is the arrival time of the batch that completes it plus the sampler's own processing of that batch. This processing is negligible: up to any output reported below, our sampler spent a median of $16\,\mu$s and at most $0.5$\,ms in total.

\paragraph{Measures.}
For each problem we clip both times at the cap, so a run without an output counts as taking the whole cap, and divide the time of rejection by ours. \Cref{tab:llm-latency} reports the mean of this ratio over problems with a 95\% bootstrap interval over problems, and the median time, by which half of the problems had an output. Rejection reaches the cap far more often, and clipping shortens its times, so the ratios likely understate the speed-up.

\begin{table}[ht]
\centering
\small
\caption{Time to the first exact output at $k=4$ with live generation, Collision-map CFTP / early-abort rejection. ``Finished'' counts problems with an output before the cap, and a median beyond the cap means that fewer than half finished. The speed-up is the mean over problems of the ratio of the two clipped times.}
\label{tab:llm-latency}
\begin{tabular}{@{}llccc@{}}
\toprule
Model & Problems & Finished & Median time (s) & Speed-up [95\% CI]\\
\midrule
1.5B & all (50) & 49 / 32 & 24 / 56 & 3.0 [2.1, 4.2]\\
 & diffuse (30) & 29 / 12 & 57 / $>$300 & 4.3 [2.9, 6.0]\\
 & intermediate (10) & 10 / 10 & 6.9 / 7.7 & 1.15 [1.00, 1.36]\\
 & concentrated (10) & 10 / 10 & 4.4 / 4.4 & 1.00\\
7B & all (40) & 32 / 22 & 78 / 242 & 1.9 [1.4, 2.5]\\
 & diffuse (22) & 14 / 4 & 333 / $>$480 & 2.3 [1.5, 3.2]\\
 & intermediate (12) & 12 / 12 & 55 / 55 & 1.6 [0.9, 2.7]\\
 & concentrated (6) & 6 / 6 & 18 / 18 & 1.00\\
\bottomrule
\end{tabular}
\end{table}

The speed-up comes from the diffuse problems. On concentrated ones both methods finish with the first batch, and the median per-problem ratio over all problems is lower than the mean, $1.3$ for the 1.5B model and $1.0$ for the 7B model. For the first output at $k=2$, $3$ and $5$, the mean speed-ups are $1.5$, $2.8$ and $2.3$ for the 1.5B model and $1.3$, $2.0$ and $2.1$ for the 7B model. For the third output at $k=4$ they are $1.6$ and $1.4$, while rejection fails to reach a third output before the cap on 29 and 23 problems.

\subsection{An exact hybrid of the two samplers}
\label{sec:llm-hybrid}
Neither sampler is cheaper on every input, and which one is cheaper depends on the unknown $p$. A hybrid can still choose between them without losing exactness if each choice depends only on the past. Ours starts with 32 outputs of Collision-map CFTP. Every 32 outputs, it estimates both costs under the empirical distribution of all samples consumed so far, that of rejection from its formula (\cref{sec:rejection-details}) and ours from 32 simulated outputs, and uses the cheaper sampler for the next 32 outputs. The estimates use computer simulation, not new generations. The samples consumed so far end at a stopping time, so the later samples are fresh and IID given the past. Each output therefore comes from a universal exact sampler run on fresh samples, has law $q_k$, and is independent of the earlier outputs. Over the 1{,}060 answer distributions of \cref{sec:llm-costs} and each $k=2,\ldots,5$, with up to 1{,}000 outputs per run, the first 32 included, the hybrid costs on average $1.01$ times as much as the cheaper fixed sampler, with 95\% intervals within $[1.00,1.02]$. At $k=4$ on MATH500 it needs on average 26.8 generations per output for the 7B model, against 28.1 for our sampler and 436 for rejection. One million hybrid outputs in each of the 16 settings of \cref{sec:more-numerics} pass the same tests.

\subsection{Bias of approximate samplers on the same answers}
\label{sec:llm-batch}
Approximate samplers trade bias for cost, and an exact sampler provides the reference that measures the bias. At $k=4$ on the MATH500 answers of the 7B model, we compare the first-collision shortcut and CALM's batch method (\cref{sec:applications}) with batches of 16, 64 and 256 generations, each charged its batch size per output. For the batch method we estimate the output distribution on each problem by averaging, over 4{,}096 independent batches, the conditional distribution of its choice given the batch. For the shortcut we use simulated outputs. \Cref{tab:llm-bias} reports the total-variation distance to $q_4(\hat p)$, averaged over problems and corrected for Monte Carlo noise. The batch method is biased at every batch size and most strongly on diffuse problems, where 256 generations per output still leave a bias of $0.024$. Our sampler is exact there at 173.

\begin{table}[ht]
\centering
\small
\caption{Generations per output and total-variation bias at $k=4$ on the MATH500 answers of the 7B model. The exact samplers have no bias by construction.}
\label{tab:llm-bias}
\begin{tabular}{@{}lrrrr@{}}
\toprule
 & \multicolumn{2}{c}{All 500 problems} & \multicolumn{2}{c}{46 diffuse problems}\\
\cmidrule(lr){2-3}\cmidrule(l){4-5}
Method & Generations & Bias & Generations & Bias\\
\midrule
First-collision shortcut & 6.2 & 0.034 & 17.6 & 0.16\\
CALM batch method, batch of 16 & 16 & 0.038 & 16 & 0.25\\
CALM batch method, batch of 64 & 64 & 0.012 & 64 & 0.083\\
CALM batch method, batch of 256 & 256 & 0.0032 & 256 & 0.024\\
Collision-map CFTP & 28.1 & 0 & 173 & 0\\
Early-abort rejection & 436 & 0 & 4{,}570 & 0\\
\bottomrule
\end{tabular}
\end{table}


\begin{thebibliography}{64}
\providecommand{\natexlab}[1]{#1}
\providecommand{\url}[1]{\texttt{#1}}
\expandafter\ifx\csname urlstyle\endcsname\relax
  \providecommand{\doi}[1]{doi: #1}\else
  \providecommand{\doi}{doi: \begingroup \urlstyle{rm}\Url}\fi

\bibitem[Acharya et~al.(2017)Acharya, Orlitsky, Suresh, and Tyagi]{acharya2017}
Jayadev Acharya, Alon Orlitsky, Ananda~Theertha Suresh, and Himanshu Tyagi.
\newblock Estimating {R{\'e}nyi} entropy of discrete distributions.
\newblock \emph{IEEE Transactions on Information Theory}, 63\penalty0
  (1):\penalty0 38--56, 2017.
\newblock \doi{10.1109/TIT.2016.2620435}.

\bibitem[Aggarwal et~al.(2015)Aggarwal, Dadush, Regev, and
  Stephens-Davidowitz]{adrs2015}
Divesh Aggarwal, Daniel Dadush, Oded Regev, and Noah Stephens-Davidowitz.
\newblock Solving the shortest vector problem in {$2^n$} time using discrete
  gaussian sampling: Extended abstract.
\newblock In \emph{Proceedings of the Forty-Seventh Annual ACM Symposium on
  Theory of Computing}, STOC '15, pp.\  733--742. Association for Computing
  Machinery, 2015.
\newblock \doi{10.1145/2746539.2746606}.
\newblock Full version: arXiv:1412.7994.

\bibitem[Alon et~al.(1999)Alon, Matias, and Szegedy]{alon1999}
Noga Alon, Yossi Matias, and Mario Szegedy.
\newblock The space complexity of approximating the frequency moments.
\newblock \emph{Journal of Computer and System Sciences}, 58\penalty0
  (1):\penalty0 137--147, 1999.
\newblock \doi{10.1006/jcss.1997.1545}.
\newblock URL \url{https://web.math.princeton.edu/~nalon/PDFS/amsz4.pdf}.

\bibitem[Arzhantsev et~al.(2026)Arzhantsev, Sakhi, and Chopin]{marginal2026}
Aleksei Arzhantsev, Otmane Sakhi, and Nicolas Chopin.
\newblock Self-consistency via marginal sharpening, 2026.
\newblock URL \url{https://arxiv.org/abs/2605.28142v1}.
\newblock Version 1, May 27, 2026.

\bibitem[Azizi et~al.(2026)Azizi, Potraghloo, Ahmadi, Kundu, and
  Pedram]{azizi2026powersmc}
Seyedarmin Azizi, Erfan~Baghaei Potraghloo, Minoo Ahmadi, Souvik Kundu, and
  Massoud Pedram.
\newblock {Power-SMC: Low-Latency Sequence-Level Power Sampling for
  Training-Free LLM Reasoning}, 2026.
\newblock URL \url{https://arxiv.org/abs/2602.10273}.

\bibitem[Camarri \& Pitman(2000)Camarri and Pitman]{camarri2000}
Michael Camarri and Jim Pitman.
\newblock Limit distributions and random trees derived from the birthday
  problem with unequal probabilities.
\newblock \emph{Electronic Journal of Probability}, 5:\penalty0 1--18, 2000.
\newblock \doi{10.1214/EJP.v5-58}.
\newblock Paper 2.

\bibitem[Chen et~al.(2026)Chen, Chewi, Daskalakis, and
  Rakhlin]{chen2026highaccuracy}
Fan Chen, Sinho Chewi, Constantinos Daskalakis, and Alexander Rakhlin.
\newblock {High-Accuracy Sampling for Diffusion Models and Log-Concave
  Distributions}.
\newblock In \emph{Proceedings of the 43rd International Conference on Machine
  Learning}, volume 306 of \emph{Proceedings of Machine Learning Research},
  pp.\  13835--13869. PMLR, 2026.
\newblock URL \url{https://proceedings.mlr.press/v306/chen26p.html}.

\bibitem[Chen et~al.(2023)Chen, Aksitov, Alon, Ren, Xiao, Yin, Prakash, Sutton,
  Wang, and Zhou]{chen2023universal}
Xinyun Chen, Renat Aksitov, Uri Alon, Jie Ren, Kefan Xiao, Pengcheng Yin,
  Sushant Prakash, Charles Sutton, Xuezhi Wang, and Denny Zhou.
\newblock {Universal Self-Consistency for Large Language Model Generation},
  2023.
\newblock URL \url{https://arxiv.org/abs/2311.17311}.

\bibitem[Crouch et~al.(2016)Crouch, McGregor, Valiant, and
  Woodruff]{crouch2016}
Michael Crouch, Andrew McGregor, Gregory Valiant, and David~P. Woodruff.
\newblock Stochastic streams: Sample complexity vs. space complexity.
\newblock In \emph{24th Annual European Symposium on Algorithms (ESA 2016)},
  volume~57 of \emph{Leibniz International Proceedings in Informatics
  (LIPIcs)}, pp.\  32:1--32:15. Schloss Dagstuhl--Leibniz-Zentrum f{\"u}r
  Informatik, 2016.
\newblock \doi{10.4230/LIPIcs.ESA.2016.32}.

\bibitem[de~Moura \& Ullrich(2021)de~Moura and Ullrich]{moura2021lean}
Leonardo de~Moura and Sebastian Ullrich.
\newblock {The Lean 4 Theorem Prover and Programming Language}.
\newblock In \emph{Automated Deduction -- CADE 28}, volume 12699 of
  \emph{Lecture Notes in Computer Science}, pp.\  625--635. Springer, 2021.
\newblock \doi{10.1007/978-3-030-79876-5_37}.
\newblock URL \url{https://lean-lang.org/papers/lean4.pdf}.

\bibitem[Dohan et~al.(2022)Dohan, Xu, Lewkowycz, Austin, Bieber, Lopes, Wu,
  Michalewski, Saurous, Sohl-Dickstein, Murphy, and Sutton]{dohan2022cascades}
David Dohan, Winnie Xu, Aitor Lewkowycz, Jacob Austin, David Bieber,
  Raphael~Gontijo Lopes, Yuhuai Wu, Henryk Michalewski, Rif~A. Saurous, Jascha
  Sohl-Dickstein, Kevin Murphy, and Charles Sutton.
\newblock {Language Model Cascades}, 2022.
\newblock URL \url{https://arxiv.org/abs/2207.10342}.

\bibitem[Doucet et~al.(2002)Doucet, Godsill, and Robert]{doucet2002same}
Arnaud Doucet, Simon~J. Godsill, and Christian~P. Robert.
\newblock Marginal maximum a posteriori estimation using {M}arkov chain {M}onte
  {C}arlo.
\newblock \emph{Statistics and Computing}, 12\penalty0 (1):\penalty0 77--84,
  2002.
\newblock \doi{10.1023/A:1013172322619}.

\bibitem[Dughmi et~al.(2017)Dughmi, Hartline, Kleinberg, and
  Niazadeh]{dughmi2017}
Shaddin Dughmi, Jason~D. Hartline, Robert Kleinberg, and Rad Niazadeh.
\newblock {Bernoulli} factories and black-box reductions in mechanism design.
\newblock In \emph{Proceedings of the 49th Annual ACM SIGACT Symposium on
  Theory of Computing}, pp.\  158--169. Association for Computing Machinery,
  2017.
\newblock \doi{10.1145/3055399.3055492}.

\bibitem[Farquhar et~al.(2024)Farquhar, Kossen, Kuhn, and
  Gal]{farquhar2024semantic}
Sebastian Farquhar, Jannik Kossen, Lorenz Kuhn, and Yarin Gal.
\newblock {Detecting hallucinations in large language models using semantic
  entropy}.
\newblock \emph{Nature}, 630:\penalty0 625--630, 2024.
\newblock \doi{10.1038/s41586-024-07421-0}.
\newblock URL \url{https://www.nature.com/articles/s41586-024-07421-0}.

\bibitem[Fill(1998)]{fill1998}
James~Allen Fill.
\newblock An interruptible algorithm for perfect sampling via {Markov} chains.
\newblock \emph{The Annals of Applied Probability}, 8\penalty0 (1):\penalty0
  131--162, 1998.
\newblock \doi{10.1214/aoap/1027961037}.
\newblock URL \url{https://www.ams.jhu.edu/~fill/papers/algo1.pdf}.

\bibitem[Fill et~al.(2000)Fill, Machida, Murdoch, and Rosenthal]{fill2000}
James~Allen Fill, Motoya Machida, Duncan~J. Murdoch, and Jeffrey~S. Rosenthal.
\newblock Extension of {Fill}'s perfect rejection sampling algorithm to general
  chains.
\newblock \emph{Random Structures \& Algorithms}, 17\penalty0 (3--4):\penalty0
  290--316, 2000.
\newblock \doi{10.1002/1098-2418(200010/12)17:3/4<290::AID-RSA6>3.0.CO;2-Q}.

\bibitem[Flajolet et~al.(1992)Flajolet, Gardy, and Thimonier]{flajolet1992}
Philippe Flajolet, Dani{\`e}le Gardy, and Lo{\"y}s Thimonier.
\newblock Birthday paradox, coupon collectors, caching algorithms and
  self-organizing search.
\newblock \emph{Discrete Applied Mathematics}, 39\penalty0 (3):\penalty0
  207--229, 1992.
\newblock \doi{10.1016/0166-218X(92)90177-C}.
\newblock URL \url{https://algo.inria.fr/flajolet/Publications/FlGaTh92.pdf}.

\bibitem[Foss \& Tweedie(1998)Foss and Tweedie]{fosstweedie1998}
S.~G. Foss and R.~L. Tweedie.
\newblock Perfect simulation and backward coupling.
\newblock \emph{Communications in Statistics. Stochastic Models}, 14\penalty0
  (1--2):\penalty0 187--203, 1998.
\newblock \doi{10.1080/15326349808807466}.

\bibitem[Hendrycks et~al.(2021)Hendrycks, Burns, Kadavath, Arora, Basart, Tang,
  Song, and Steinhardt]{hendrycks2021math}
Dan Hendrycks, Collin Burns, Saurav Kadavath, Akul Arora, Steven Basart, Eric
  Tang, Dawn Song, and Jacob Steinhardt.
\newblock Measuring mathematical problem solving with the {MATH} dataset.
\newblock In \emph{Proceedings of the Neural Information Processing Systems
  Track on Datasets and Benchmarks}, volume~1, 2021.

\bibitem[Holm(1979)]{holm1979}
Sture Holm.
\newblock A simple sequentially rejective multiple test procedure.
\newblock \emph{Scandinavian Journal of Statistics}, 6\penalty0 (2):\penalty0
  65--70, 1979.

\bibitem[Holst(1995)]{holst1995}
Lars Holst.
\newblock The general birthday problem.
\newblock \emph{Random Structures \& Algorithms}, 6\penalty0 (2--3):\penalty0
  201--208, 1995.
\newblock \doi{10.1002/rsa.3240060207}.

\bibitem[Holtzman et~al.(2020)Holtzman, Buys, Du, Forbes, and
  Choi]{holtzman2020degeneration}
Ari Holtzman, Jan Buys, Li~Du, Maxwell Forbes, and Yejin Choi.
\newblock {The Curious Case of Neural Text Degeneration}.
\newblock In \emph{International Conference on Learning Representations}, 2020.
\newblock URL \url{https://openreview.net/forum?id=rygGQyrFvH}.

\bibitem[Huber(2004)]{huber2004}
Mark Huber.
\newblock Perfect sampling using bounding chains.
\newblock \emph{The Annals of Applied Probability}, 14\penalty0 (2):\penalty0
  734--753, 2004.
\newblock \doi{10.1214/105051604000000080}.

\bibitem[Huber(2016)]{huber2016}
Mark Huber.
\newblock Nearly optimal {Bernoulli} factories for linear functions.
\newblock \emph{Combinatorics, Probability and Computing}, 25\penalty0
  (4):\penalty0 577--591, 2016.
\newblock \doi{10.1017/S0963548315000371}.

\bibitem[Huber(2017)]{huber2017}
Mark Huber.
\newblock Optimal linear {Bernoulli} factories for small mean problems.
\newblock \emph{Methodology and Computing in Applied Probability}, 19\penalty0
  (2):\penalty0 631--645, 2017.
\newblock \doi{10.1007/s11009-016-9518-3}.

\bibitem[Iyer(2025)]{iyer_markov_notes}
Gautam Iyer.
\newblock Markov chains: Introduction.
\newblock Carnegie Mellon University, 21-326 course notes, 2025.
\newblock URL
  \url{https://www.math.cmu.edu/~gautam/c/2025-326/notes/markov1.html}.
\newblock Examples 15 and 20: gambler's ruin probabilities and absorption
  times. Accessed September 19, 2026.

\bibitem[Jayaram \& Woodruff(2021)Jayaram and Woodruff]{jayaram2021}
Rajesh Jayaram and David~P. Woodruff.
\newblock Perfect {$L_p$} sampling in a data stream.
\newblock \emph{SIAM Journal on Computing}, 50\penalty0 (2):\penalty0 382--439,
  2021.
\newblock \doi{10.1137/18M1229912}.

\bibitem[Jayaram et~al.(2022)Jayaram, Woodruff, and Zhou]{jayaram2022}
Rajesh Jayaram, David~P. Woodruff, and Samson Zhou.
\newblock Truly perfect samplers for data streams and sliding windows.
\newblock In \emph{Proceedings of the 41st ACM SIGMOD-SIGACT-SIGAI Symposium on
  Principles of Database Systems}, pp.\  29--40. Association for Computing
  Machinery, 2022.
\newblock \doi{10.1145/3517804.3524139}.

\bibitem[Ji et~al.(2026)Ji, Tutunov, Zimmer, and Bou~Ammar]{ji2026scalable}
Xiaotong Ji, Rasul Tutunov, Matthieu Zimmer, and Haitham Bou~Ammar.
\newblock {Scalable Power Sampling: Unlocking Efficient, Training-Free
  Reasoning for LLMs via Distribution Sharpening}.
\newblock In \emph{Proceedings of the 43rd International Conference on Machine
  Learning}, volume 306 of \emph{Proceedings of Machine Learning Research},
  pp.\  51578--51610. PMLR, 2026.
\newblock URL \url{https://proceedings.mlr.press/v306/ji26j.html}.

\bibitem[Karan \& Du(2026)Karan and Du]{karan2026reasoning}
Aayush Karan and Yilun Du.
\newblock {Reasoning with Sampling: Your Base Model is Smarter Than You Think}.
\newblock In \emph{International Conference on Learning Representations}, 2026.
\newblock URL
  \url{https://proceedings.iclr.cc/paper_files/paper/2026/hash/01498f17142547dadb60999c39bd0a09-Abstract-Conference.html}.

\bibitem[Keane \& O'Brien(1994)Keane and O'Brien]{keane1994}
M.~S. Keane and George~L. O'Brien.
\newblock A {Bernoulli} factory.
\newblock \emph{ACM Transactions on Modeling and Computer Simulation},
  4\penalty0 (2):\penalty0 213--219, 1994.
\newblock \doi{10.1145/175007.175019}.

\bibitem[Kendall \& M{\o}ller(2000)Kendall and M{\o}ller]{kendallmoller2000}
Wilfrid~S. Kendall and Jesper M{\o}ller.
\newblock Perfect simulation using dominating processes on ordered spaces, with
  application to locally stable point processes.
\newblock \emph{Advances in Applied Probability}, 32\penalty0 (3):\penalty0
  844--865, 2000.
\newblock \doi{10.1239/aap/1013540247}.

\bibitem[Kuhn et~al.(2023)Kuhn, Gal, and Farquhar]{kuhn2023semantic}
Lorenz Kuhn, Yarin Gal, and Sebastian Farquhar.
\newblock {Semantic Uncertainty: Linguistic Invariances for Uncertainty
  Estimation in Natural Language Generation}.
\newblock In \emph{International Conference on Learning Representations}, 2023.
\newblock URL \url{https://openreview.net/forum?id=VD-AYtP0dve}.

\bibitem[Kwon et~al.(2023)Kwon, Li, Zhuang, Sheng, Zheng, Yu, Gonzalez, Zhang,
  and Stoica]{kwon2023vllm}
Woosuk Kwon, Zhuohan Li, Siyuan Zhuang, Ying Sheng, Lianmin Zheng, Cody~Hao Yu,
  Joseph~E. Gonzalez, Hao Zhang, and Ion Stoica.
\newblock Efficient memory management for large language model serving with
  {PagedAttention}.
\newblock In \emph{Proceedings of the 29th Symposium on Operating Systems
  Principles}, pp.\  611--626, 2023.

\bibitem[{\L}atuszy{\'n}ski et~al.(2011){\L}atuszy{\'n}ski, Kosmidis,
  Papaspiliopoulos, and Roberts]{latuszynski2011}
Krzysztof {\L}atuszy{\'n}ski, Ioannis Kosmidis, Omiros Papaspiliopoulos, and
  Gareth~O. Roberts.
\newblock Simulating events of unknown probabilities via reverse time
  martingales.
\newblock \emph{Random Structures \& Algorithms}, 38\penalty0 (4):\penalty0
  441--452, 2011.
\newblock \doi{10.1002/rsa.20333}.

\bibitem[Lew et~al.(2023)Lew, Zhi-Xuan, Grand, and Mansinghka]{lew2023smc}
Alexander~K. Lew, Tan Zhi-Xuan, Gabriel Grand, and Vikash~K. Mansinghka.
\newblock {Sequential Monte Carlo Steering of Large Language Models using
  Probabilistic Programs}, 2023.
\newblock URL \url{https://arxiv.org/abs/2306.03081}.

\bibitem[Li et~al.(2026{\natexlab{a}})Li, Yan, Zhang, Zhong, Liu, and
  Lee]{li2026magicmpemba}
Han-Ze Li, Xianquan Yan, Yi-Rui Zhang, Jian-Xin Zhong, Shuo Liu, and Ching~Hua
  Lee.
\newblock {Observing the magic Mpemba effect in localized dynamics on a digital
  quantum computer}, 2026{\natexlab{a}}.
\newblock URL \url{https://arxiv.org/abs/2610.08769}.

\bibitem[Li et~al.(2026{\natexlab{b}})Li, Yan, Zhao, Zhang, Liu, Lee, and
  Zhong]{li2026magicq}
Han-Ze Li, Xianquan Yan, Yu-Jun Zhao, Yi-Rui Zhang, Shuo Liu, Ching~Hua Lee,
  and Jian-Xin Zhong.
\newblock {MagicQ: a high-performance library for studying quantum magic in
  pure and mixed many-body states}, 2026{\natexlab{b}}.
\newblock URL \url{https://arxiv.org/abs/2612.20433}.

\bibitem[Li et~al.(2026{\natexlab{c}})Li, Yang, Yan, Koh, Lee, and
  Shen]{li2026practical}
Han-Ze Li, Mengjie Yang, Xianquan Yan, Dax~Enshan Koh, Ching~Hua Lee, and
  Ruizhe Shen.
\newblock {Practical Error Suppression and Mitigation for Reliable Quantum
  Computing}, 2026{\natexlab{c}}.
\newblock URL \url{https://arxiv.org/abs/2608.20453}.

\bibitem[Li et~al.(2026{\natexlab{d}})Li, Yan, Li, Yin, and
  Liu]{li2026relaxation}
Jiaqiang Li, Xianquan Yan, Han-Ze Li, Shuai Yin, and Shuo Liu.
\newblock {Relaxation Critical Dynamics of Strong-to-Weak Spontaneous Symmetry
  Breaking}, 2026{\natexlab{d}}.
\newblock URL \url{https://arxiv.org/abs/2611.20581}.

\bibitem[Lightman et~al.(2024)Lightman, Kosaraju, Burda, Edwards, Baker, Lee,
  Leike, Schulman, Sutskever, and Cobbe]{lightman2024verify}
Hunter Lightman, Vineet Kosaraju, Yura Burda, Harri Edwards, Bowen Baker, Teddy
  Lee, Jan Leike, John Schulman, Ilya Sutskever, and Karl Cobbe.
\newblock Let's verify step by step.
\newblock In \emph{International Conference on Learning Representations}, 2024.

\bibitem[Liu et~al.(2027)Liu, Zhang, Yao, Zhong, Han, Yan, Chen, and
  Pan]{liu2026router}
Kehan Liu, Jialin Zhang, Yinghua Yao, Zhiqiang Zhong, Fei Han, Xianquan Yan,
  Nancy~F. Chen, and Yuangang Pan.
\newblock {The Router Is Already in the ARMs: Disagreement-Guided
  Multi-Objective Test-Time Alignment for LLMs}.
\newblock In \emph{International Conference on Learning Representations}, 2027.
\newblock URL \url{https://openreview.net/forum?id=c4Ev1YuUfc}.

\bibitem[Lou et~al.(2024)Lou, Meng, and Ermon]{lou2024sedd}
Aaron Lou, Chenlin Meng, and Stefano Ermon.
\newblock {Discrete Diffusion Modeling by Estimating the Ratios of the Data
  Distribution}.
\newblock In \emph{Proceedings of the 41st International Conference on Machine
  Learning}, volume 235 of \emph{Proceedings of Machine Learning Research},
  pp.\  32819--32848. PMLR, 2024.
\newblock URL \url{https://proceedings.mlr.press/v235/lou24a.html}.

\bibitem[Mendo(2019)]{mendo2019}
Luis Mendo.
\newblock An asymptotically optimal {Bernoulli} factory for certain functions
  that can be expressed as power series.
\newblock \emph{Stochastic Processes and their Applications}, 129\penalty0
  (11):\penalty0 4366--4384, 2019.
\newblock \doi{10.1016/j.spa.2018.11.017}.

\bibitem[Morina et~al.(2022)Morina, {\L}atuszy{\'n}ski, Nayar, and
  Wendland]{morina2022}
Giulio Morina, Krzysztof {\L}atuszy{\'n}ski, Piotr Nayar, and Alex Wendland.
\newblock From the {Bernoulli} factory to a dice enterprise via perfect
  sampling of {Markov} chains.
\newblock \emph{The Annals of Applied Probability}, 32\penalty0 (1):\penalty0
  327--359, 2022.
\newblock \doi{10.1214/21-AAP1679}.

\bibitem[Murdoch \& Green(1998)Murdoch and Green]{murdoch1998}
D.~J. Murdoch and P.~J. Green.
\newblock Exact sampling from a continuous state space.
\newblock \emph{Scandinavian Journal of Statistics}, 25\penalty0 (3):\penalty0
  483--502, 1998.
\newblock \doi{10.1111/1467-9469.00116}.

\bibitem[Nacu \& Peres(2005)Nacu and Peres]{nacuperes2005}
{\c S}erban Nacu and Yuval Peres.
\newblock Fast simulation of new coins from old.
\newblock \emph{The Annals of Applied Probability}, 15\penalty0 (1A):\penalty0
  93--115, 2005.
\newblock \doi{10.1214/105051604000000549}.

\bibitem[Niazadeh et~al.(2023)Niazadeh, Paes~Leme, and Schneider]{niazadeh2023}
Rad Niazadeh, Renato Paes~Leme, and Jon Schneider.
\newblock Combinatorial {Bernoulli} factories.
\newblock \emph{Bernoulli}, 29\penalty0 (2):\penalty0 1246--1274, 2023.
\newblock \doi{10.3150/22-BEJ1497}.

\bibitem[Nie et~al.(2025)Nie, Zhu, You, Zhang, Ou, Hu, Zhou, Lin, Wen, and
  Li]{nie2025llada}
Shen Nie, Fengqi Zhu, Zebin You, Xiaolu Zhang, Jingyang Ou, Jun Hu, Jun Zhou,
  Yankai Lin, Ji-Rong Wen, and Chongxuan Li.
\newblock {Large Language Diffusion Models}.
\newblock In \emph{Advances in Neural Information Processing Systems},
  volume~38, 2025.
\newblock URL
  \url{https://proceedings.neurips.cc/paper_files/paper/2025/hash/48b383b24230e0e6e649d9c98dae4d8c-Abstract-Conference.html}.

\bibitem[Obremski \& Skorski(2017)Obremski and Skorski]{obremski2017}
Maciej Obremski and Maciej Skorski.
\newblock {R{\'e}nyi} entropy estimation revisited.
\newblock In \emph{Approximation, Randomization, and Combinatorial
  Optimization. Algorithms and Techniques (APPROX/RANDOM 2017)}, volume~81 of
  \emph{Leibniz International Proceedings in Informatics (LIPIcs)}, pp.\
  20:1--20:15. Schloss Dagstuhl--Leibniz-Zentrum f{\"u}r Informatik, 2017.
\newblock \doi{10.4230/LIPIcs.APPROX-RANDOM.2017.20}.

\bibitem[Paes~Leme \& Schneider(2026)Paes~Leme and
  Schneider]{lemeschneider2026}
Renato Paes~Leme and Jon Schneider.
\newblock Note on finite-automata {Bernoulli} factories for rational functions,
  2026.
\newblock URL \url{https://arxiv.org/abs/2606.29595v1}.
\newblock Version 1, June 28, 2026.

\bibitem[Propp \& Wilson(1996)Propp and Wilson]{propp1996}
James~Gary Propp and David~Bruce Wilson.
\newblock Exact sampling with coupled {Markov} chains and applications to
  statistical mechanics.
\newblock \emph{Random Structures \& Algorithms}, 9\penalty0 (1--2):\penalty0
  223--252, 1996.
\newblock
  \doi{10.1002/(SICI)1098-2418(199608/09)9:1/2<223::AID-RSA14>3.0.CO;2-O}.

\bibitem[Propp \& Wilson(1998)Propp and Wilson]{propp1998}
James~Gary Propp and David~Bruce Wilson.
\newblock How to get a perfectly random sample from a generic {Markov} chain
  and generate a random spanning tree of a directed graph.
\newblock \emph{Journal of Algorithms}, 27\penalty0 (2):\penalty0 170--217,
  1998.
\newblock \doi{10.1006/jagm.1997.0917}.
\newblock URL
  \url{https://www2.stat.duke.edu/~scs/Projects/Trees/Theory/ProppWilson1998.pdf}.

\bibitem[{Qwen Team}(2024)]{qwen2024}
{Qwen Team}.
\newblock {Qwen2.5} technical report, 2024.
\newblock URL \url{https://arxiv.org/abs/2412.15115}.

\bibitem[R{\'e}nyi(1961)]{renyi1961}
Alfr{\'e}d R{\'e}nyi.
\newblock On measures of entropy and information.
\newblock In \emph{Proceedings of the Fourth Berkeley Symposium on Mathematical
  Statistics and Probability}, volume~1, pp.\  547--561. University of
  California Press, 1961.
\newblock URL
  \url{https://static.renyi.hu/renyi_cikkek/1961_on_measures_of_entropy_and_information.pdf}.

\bibitem[Sahoo et~al.(2024)Sahoo, Arriola, Schiff, Gokaslan, Marroquin, Chiu,
  Rush, and Kuleshov]{mdlm2024}
Subham~Sekhar Sahoo, Marianne Arriola, Yair Schiff, Aaron Gokaslan, Edgar
  Marroquin, Justin~T Chiu, Alexander Rush, and Volodymyr Kuleshov.
\newblock Simple and effective masked diffusion language models.
\newblock In \emph{Advances in Neural Information Processing Systems},
  volume~37, pp.\  130136--130184. Curran Associates, Inc., 2024.
\newblock \doi{10.52202/079017-4135}.
\newblock URL
  \url{https://proceedings.neurips.cc/paper_files/paper/2024/hash/eb0b13cc515724ab8015bc978fdde0ad-Abstract-Conference.html}.

\bibitem[Schmon et~al.(2019)Schmon, Doucet, and Deligiannidis]{schmon2019}
Sebastian~M. Schmon, Arnaud Doucet, and George Deligiannidis.
\newblock {Bernoulli} race particle filters.
\newblock In \emph{Proceedings of the Twenty-Second International Conference on
  Artificial Intelligence and Statistics}, volume~89 of \emph{Proceedings of
  Machine Learning Research}, pp.\  2350--2358. PMLR, 2019.
\newblock URL \url{https://proceedings.mlr.press/v89/schmon19a.html}.

\bibitem[Shao et~al.(2025)Shao, Li, Meng, and Zhou]{calm2025}
Chenze Shao, Darren Li, Fandong Meng, and Jie Zhou.
\newblock Continuous autoregressive language models, 2025.
\newblock URL \url{https://arxiv.org/abs/2510.27688v1}.
\newblock Version 1, October 31, 2025.

\bibitem[Snell et~al.(2025)Snell, Lee, Xu, and Kumar]{snell2025scaling}
Charlie Snell, Jaehoon Lee, Kelvin Xu, and Aviral Kumar.
\newblock {Scaling LLM Test-Time Compute Optimally Can be More Effective than
  Scaling Parameters for Reasoning}.
\newblock In \emph{International Conference on Learning Representations}, 2025.
\newblock URL
  \url{https://proceedings.iclr.cc/paper_files/paper/2025/hash/1b623663fd9b874366f3ce019fdfdd44-Abstract-Conference.html}.

\bibitem[{The mathlib Community}(2020)]{mathlib2020}
{The mathlib Community}.
\newblock {The Lean Mathematical Library}.
\newblock In \emph{Proceedings of the 9th ACM SIGPLAN International Conference
  on Certified Programs and Proofs}, pp.\  367--381. Association for Computing
  Machinery, 2020.
\newblock \doi{10.1145/3372885.3373824}.
\newblock URL
  \url{https://leanprover-community.github.io/papers/mathlib-paper.pdf}.

\bibitem[Wang et~al.(2023)Wang, Wei, Schuurmans, Le, Chi, Narang, Chowdhery,
  and Zhou]{wang2023selfconsistency}
Xuezhi Wang, Jason Wei, Dale Schuurmans, Quoc Le, Ed~Chi, Sharan Narang,
  Aakanksha Chowdhery, and Denny Zhou.
\newblock {Self-Consistency Improves Chain of Thought Reasoning in Language
  Models}.
\newblock In \emph{International Conference on Learning Representations}, 2023.
\newblock URL \url{https://openreview.net/forum?id=1PL1NIMMrw}.

\bibitem[Wilson(2000)]{wilson2000}
David~Bruce Wilson.
\newblock How to couple from the past using a read-once source of randomness.
\newblock \emph{Random Structures \& Algorithms}, 16\penalty0 (1):\penalty0
  85--113, 2000.
\newblock \doi{10.1002/(SICI)1098-2418(200001)16:1<85::AID-RSA6>3.0.CO;2-H}.

\bibitem[Zhao et~al.(2024)Zhao, Brekelmans, Makhzani, and
  Grosse]{zhao2024twisted}
Stephen Zhao, Rob Brekelmans, Alireza Makhzani, and Roger Grosse.
\newblock {Probabilistic Inference in Language Models via Twisted Sequential
  Monte Carlo}.
\newblock In \emph{Proceedings of the 41st International Conference on Machine
  Learning}, volume 235 of \emph{Proceedings of Machine Learning Research},
  pp.\  60704--60748. PMLR, 2024.
\newblock URL \url{https://proceedings.mlr.press/v235/zhao24c.html}.

\bibitem[Zhou et~al.(2026)Zhou, Mehrotra, and Liu]{zhou2026cutting}
Felix Zhou, Anay Mehrotra, and Quanquan~C. Liu.
\newblock {Reasoning with Sampling: Cutting at Decision Points}.
\newblock In \emph{Advances in Neural Information Processing Systems}, 2026.
\newblock URL \url{https://neurips.cc/virtual/2026/poster/153230}.

\end{thebibliography}
\end{document}